\documentclass[11pt]{article}
\usepackage[T1]{fontenc}
\usepackage[utf8]{inputenc}
\usepackage[letterpaper,margin=1in]{geometry}
\usepackage{amsmath,amsthm}
\usepackage{newtxtext}
\usepackage{newtxmath}
\usepackage{microtype}
\usepackage{graphicx}
\usepackage[table]{xcolor}
\usepackage[numbers,sort&compress]{natbib}
\usepackage{authblk}
\usepackage[font=small,labelfont=bf]{caption}
\usepackage{booktabs,longtable,multirow,makecell,tabularx,array}
\usepackage{enumitem}
\usepackage{tikz}
\usetikzlibrary{arrows.meta,positioning,fit,calc,shapes.geometric}
\usepackage{pgfplots}
\pgfplotsset{compat=1.18}
\usepackage{xspace}
\usepackage[ruled,vlined,linesnumbered]{algorithm2e}
\usepackage[colorlinks=true,allcolors=blue!50!black]{hyperref}
\usepackage{url}

\newcolumntype{L}[1]{>{\raggedright\arraybackslash}p{#1}}
\newcolumntype{C}[1]{>{\centering\arraybackslash}p{#1}}
\newcolumntype{Y}{>{\raggedright\arraybackslash}X}
\newcommand{\Description}[2][]{}
\newcommand{\fitbox}[1]{\resizebox{\ifdim\width>\linewidth\linewidth\else\width\fi}{!}{#1}}
\newcommand{\Porc}{\ensuremath{P^{\mathrm{orc}}}\xspace}
\newcommand{\Pseq}{\ensuremath{P^{\mathrm{seq}}}\xspace}
\newcommand{\Pcd}{\ensuremath{P^{\mathrm{cd}}}\xspace}
\newcommand{\piDR}{\ensuremath{\pi^{\mathrm{DR}}}\xspace}
\newcommand{\pineg}{\ensuremath{\pi^{\mathrm{neg}}}\xspace}
\newcommand{\pich}{\ensuremath{\pi^{\mathrm{ch}}}\xspace}

\newcommand{\Jop}{J_{\mathrm{op}}}
\newcommand{\Jnet}{J_{\mathrm{net}}}

\newcommand{\PDR}[1][d]{P^{\mathrm{DR}}_{#1}}
\newcommand{\Phist}{P^{\mathrm{hist}}}
\newcommand{\Cinc}[1][d]{C^{\mathrm{rev}}_{#1}}
\newcommand{\Cpen}[1][d]{C^{\mathrm{pen}}_{#1}}
\newcommand{\TDR}[1][d]{\mathcal{T}^{\mathrm{DR}}_{#1}}
\newcommand{\Tpeak}{\mathcal{T}^{\mathrm{peak}}}
\newcommand{\Earr}{E_{\mathrm{arr}}}
\newcommand{\Ereq}{E_{\mathrm{req}}}
\newcommand{\Eneg}{E_{\mathrm{neg}}}
\newcommand{\Edep}{E_{\mathrm{dep}}}
\newcommand{\Eext}{E_{\mathrm{ext}}}
\newcommand{\Emin}{E_{\min}}
\newcommand{\Emax}{E_{\max}}
\newcommand{\tarr}{t_{\mathrm{arr}}}
\newcommand{\treq}{t_{\mathrm{req}}}
\newcommand{\tdep}{t_{\mathrm{dep}}}
\newcommand{\KE}{K_{E,t}}
\newcommand{\KDC}{K_{\mathrm{DC}}}
\newcommand{\KDR}{K_{\mathrm{DR}}}
\newcommand{\KFSL}{K_{\mathrm{FSL}}}
\newcommand{\Kbatt}{K_{\mathrm{batt}}}
\newcommand{\KSOC}{K_{\mathrm{SOC}}}
\newcommand{\Kext}{\zeta^{\mathrm{ext}}}
\newcommand{\pmaxpast}{p^{\max}_{\mathrm{past}}}

\newcommand{\E}{\mathbb{E}}

\newcommand{\Q}{\mathcal{Q}}

\DeclareMathOperator*{\argmax}{arg\,max}
\DeclareMathOperator*{\argmin}{arg\,min}

\theoremstyle{definition}
\newtheorem{assumption}{Assumption}

\newcommand{\MCsave}{\$159}
\newcommand{\MCsavepct}{3.3\%}
\newcommand{\MCsaveci}{[\$42, \$214]}
\newcommand{\MCwins}{36 of 40}

\title{\bfseries PACT: Planning Across Coupled Decisions and Timescales in Vehicle-to-Building (V2B) Systems}
\author[1]{Rishav Sen\thanks{Correspondence: \texttt{rishav.sen@vanderbilt.edu}}}
\author[1]{Fangqi Liu}
\author[1]{Jose Paolo Talusan}
\author[2]{Ava Pettet}
\author[2]{Kensuke Murai}
\author[1]{Ayan Mukhopadhyay}
\author[1]{Abhishek Dubey}
\affil[1]{Vanderbilt University, Nashville, TN, USA}
\affil[2]{Nissan Advanced Technology Center -- Silicon Valley, Santa Clara, CA, USA}
\date{Accepted at the 26th International Conference on\\Autonomous Agents and Multiagent Systems (AAMAS 2027)}

\begin{document}
\maketitle

\begin{abstract}

Commercial buildings can earn demand-response (DR) revenue by committing in advance to grid power limits, while using bidirectional electric vehicle (EV) charging through vehicle-to-building (V2B) systems to reduce energy and peak-demand costs. However, these commitments must be made before future building loads, EV availability, and drivers' willingness to accept compensation for charging flexibility are known. This creates a sequential decision problem spanning three coupled decisions: advance DR commitments establish revenue and penalty exposure, voluntary negotiation determines available charging flexibility, and real-time charging governs whether commitments can be met. These decisions also have long-term consequences, as charging and off-site travel determine the energy available when EVs return, while peak demand affects costs throughout the billing month. Optimizing these decisions independently can therefore lead to commitments that do not match the flexibility available to deliver them, poorly valued flexibility, and higher operating costs.
We propose PACT, a multi-timescale framework that coordinates advance DR commitments, incentive-based user negotiation, and real-time charging. PACT combines a learned commitment-value model that anticipates downstream negotiation and charging outcomes with Monte Carlo model predictive control (MC-MPC) for online decisions. Through shared system states and sampled futures, its controllers evaluate negotiation offers and charging actions against outstanding DR obligations, uncertain future conditions, and long-horizon costs. Crucially, PACT maintains battery energy across recurring EV visits, causing current decisions to impact future flexibility and DR commitments.
Using industry-provided building-load data and EV telemetry, we evaluate PACT through simulation of a workplace system with 15 bidirectional EVs and chargers. In paired comparisons, PACT reduces mean monthly operator net cost by \MCsavepct{} relative to the strongest of the DR commitment baselines and costs less in \MCwins{} episodes. It also lowers user charging costs by 14\% per kWh relative to fixed-price charging and maintains over 91\% user participation. These savings come from balancing DR revenue against penalties, not from maximizing compliance: PACT accepts frequent, mostly small exceedances of its committed limit when the added revenue outweighs the penalty. The results demonstrate the economic value of anticipating voluntary participation and coordinating commitments with charging decisions across multiple timescales.

\end{abstract}

\noindent\textbf{Keywords:} Vehicle-to-building; multiagent coordination; demand response; automated negotiation; stochastic planning; recurring agents

\section{Introduction}\label{sec:intro}

Workplace vehicle-to-building (V2B) systems use parked electric vehicles (EVs) to reduce time-of-use electricity charges and monthly peak-demand costs through bidirectional charging~\cite{he2022v2b,tanguy2016v2b,neubauer2015btm}. Buildings can also earn demand-response (DR) revenue by committing in advance to a reduction in grid draw, establishing a firm service level (FSL). Larger reductions offer more revenue but increase penalties if the limit is exceeded~\cite{pge2024cbp,pge2024bip}. To support these commitments, operators can compensate EV users for accepting less charge or departing later. However, participation is voluntary and users' willingness to adjust is private~\cite{sen2026consent}. The operator must therefore commit before knowing future building loads, EV availability, or how much flexibility users will provide.

These decisions are closely linked across timescales. DR commitments determine the value of flexibility, negotiated agreements constrain charging, and charging determines both commitment delivery and future energy availability. Workplace EVs return across multiple days with battery energy shaped by earlier charging and off-site travel. Discharging an EV to meet today's commitment may increase its charging needs tomorrow, while a new demand peak can raise costs for the entire billing month. Thus, flexibility that reduces immediate DR penalties may increase future operating costs.

Prior work has considered contracts, market commitments, and vehicle dispatch jointly~\cite{broneske2017contracts,rahman2023v2g,elsayed2025planning}. Other approaches negotiate charging requirements within individual visits~\cite{sen2026consent} or track battery energy across recurring visits under fixed requirements~\cite{sen2026pv2b}. However, these formulations do not jointly account for how advance DR commitments depend on subsequent voluntary negotiation, or how the resulting charging decisions affect future energy availability and monthly costs. This raises a central question: \emph{How much demand reduction should a building promise when delivery depends on voluntarily negotiated flexibility and battery energy shaped by earlier decisions?}

\begin{figure}[t]
\centering
\includegraphics[width=\linewidth]{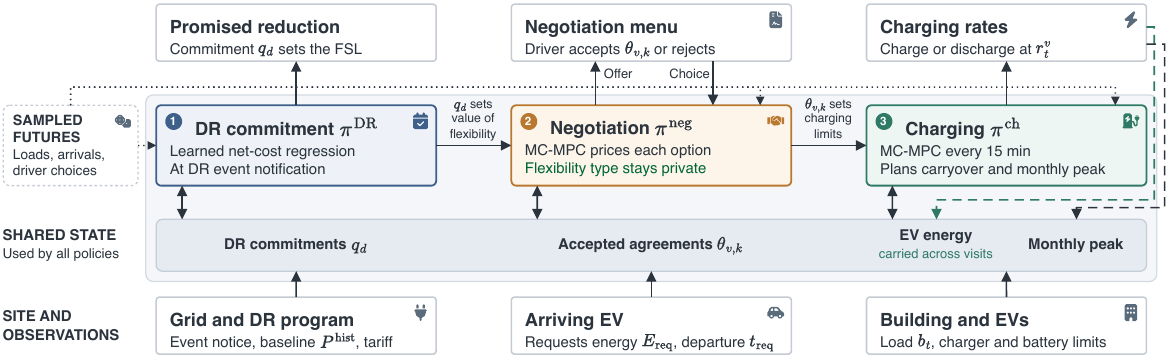}
\caption{PACT coordinates advance demand-response (DR) commitments, voluntary agreements and charging. Drivers choose from priced flexibility options or reject. Energy carried across visits changes later agreements and commitments; all stages use shared state and forecasts.}
\Description{Three operator policies use shared state and forecasts: advance commitment, arrival-time negotiation, and real-time charging. A driver outside the operator chooses from a priced menu or rejects all offers. Charging feeds back into state, including energy carried to later visits and the monthly peak.}
\label{fig:system}
\end{figure}

We address this question through {PACT}, a framework that coordinates advance DR commitments, user negotiation, and real-time charging. As shown in Figure~\ref{fig:system}, the operator selects an FSL before a DR event, offers priced charging and departure options at vehicle arrival, and controls charging under accepted agreements. These decisions minimize expected net operator cost, accounting for electricity charges, DR settlements, battery wear, charging shortfalls, and user payments. The policies share commitments, agreements, vehicle energy across visits, and the running monthly peak.

PACT combines a learned commitment-value model with Monte Carlo model predictive control (MC-MPC)~\cite{shapiro2021lectures}. The commitment model, trained on counterfactual simulation rollouts, estimates the cost of candidate FSLs under subsequent negotiation and charging. At arrival, MC-MPC evaluates flexibility offers against outstanding commitments and future operating costs without observing users' private preferences. During operation, MC-MPC updates charging decisions while accounting for accepted agreements, uncertain future conditions, and energy carried across visits. Thus, commitments anticipate downstream decisions, while negotiation and charging adapt to obligations already made. Negotiation is a single-shot, state-dependent menu of priced options, with pricing based on~\cite{sen2026consent} and energy carryover on~\cite{sen2026pv2b}. Our contribution is to learn advance commitments before drivers accept or reject these offers, and to integrate the three decisions.

The paper makes three contributions:
\begin{itemize}
\item \textbf{Coupled sequential formulation.} We formulate advance DR commitments, voluntary negotiation with privately informed users, and real-time V2B charging as a joint decision problem with battery energy carried across visits and monthly peak-demand costs.

\item \textbf{PACT coordination framework.} We develop a learned rule for advance DR commitments, coupled with MC-MPC negotiation and persistence-aware charging. Counterfactual rollouts allow commitments to anticipate subsequent decisions, while shared states and sampled futures allow online controllers to account for existing obligations and future resource availability.

\item \textbf{Robust evaluation.} We evaluate PACT using industry-provided building-load and EV telemetry data. In simulations with 15 bidirectional EVs and chargers, PACT reduces mean monthly operator net cost by \MCsavepct{} relative to the strongest DR commitment baseline and user cost per kWh by 14\% relative to fixed-price charging, while retaining 91\% participation. We also report paired comparisons, compliance, and other DR programs.

\end{itemize}

\section{Related Work}\label{sec:related}

Procurement mechanisms study how a buyer obtains resources from participants with private costs. Supply-contract auctions jointly determine quantities and payments~\cite{chen2007supply}, while online procurement mechanisms address budget and task targets under uncertain participation~\cite{badanidiyuru2012learning,singer2013pricing}. Dynamic mechanism design extends this perspective to repeated interactions and evolving private information~\cite{pavan2014dynamic,cavallo2009persistent}. Related work studies commitment to future mechanisms~\cite{doval2022limited} and the effects of current allocations on participants' future earning opportunities~\cite{ma2022spatio}. These studies establish foundations for acquiring privately controlled resources while accounting for participation incentives and future consequences. In PACT, the operator must additionally commit to an external service level before acquiring flexibility from users, and using that flexibility changes the physical resources available in later interactions.

In energy systems, incentive mechanisms recruit participants to achieve aggregate demand-reduction targets~\cite{muthirayan2019dr}. Two-stage DR mechanisms also connect advance decisions based on reported distributions with delivery and payments after uncertainty is resolved~\cite{satchidanandan2022twostage}. For EVs, Broneske and Wozabal~\cite{broneske2017contracts} study contract parameters and reserve-market participation within a stochastic V2G planning framework. Rahman et al.~\cite{rahman2023v2g} offer arriving EVs menus of fixed-term contracts that specify discharge rights and compensation, then schedule charging against day-ahead market commitments while satisfying the users' original energy requirements and deadlines. More recently, Elsayed et al.~\cite{elsayed2025planning} propose a three-stage V2B/V2G planning and contracting framework for DR, including minimum participation duration, arrival SoC conditions, emergency departure provisions, and profit/penalty sharing. Commit-then-deliver problems also arise in electricity markets: Vandael et al.~\cite{vandael2015reinforcement} learn day-ahead charging plans for an EV fleet, and Jiang and Powell~\cite{jiang2015optimal} optimize hour-ahead bids backed by battery storage. Neither models how deliverable flexibility depends on priced changes to users' charging requirements. Together, these works demonstrate that commitments, owner incentives, and vehicle operation can be jointly considered. PACT instead focuses on how a building should select an advance power-draw limit when subsequent voluntary agreements change requested energy and departure times, and when the resulting charging decisions affect future visits and monthly demand costs.

Charging mechanisms account for user preferences through deadlines, auctions, and service menus~\cite{bitar2012deadline,gerding2011online,bae2021inducing}. Negotiation-based V2B charging compensates users for accepting lower requested energy or later departure, using forecast operational savings to construct offers~\cite{sen2026consent}. This approach does not consider advance DR commitments or battery energy carried across recurring visits. Separately, V2B charging using MPC has been studied to provide online control~\cite{diaz2026open}. P-V2B~\cite{sen2026pv2b} extends this control to recurring EVs, tracking their battery energy between visits to evaluate charging decisions against long-horizon costs. However, both approaches assume fixed user charging requirements and do not optimize for advance DR commitments. Thus, negotiation changes the requirements under which charging is performed, while persistence changes how the consequences of those requirements should be valued.

PACT addresses the interaction between advance DR obligations, voluntarily negotiated charging requirements, and persistent EV energy. Unlike fixed-term discharge-right contracts, negotiation directly changes the departure and energy constraints that govern charging. Unlike visit-level negotiation, the value of flexibility includes outstanding DR penalties, future charging needs, and the monthly demand peak. Unlike persistence-aware charging with fixed requirements, future resource availability also depends on negotiated user choices. PACT coordinates these dependencies through commitment values learned from downstream policy rollouts and online MC-MPC controllers that share commitments, agreements, vehicle energy, and demand-peak state. This provides a computational approach to evaluating promises of future service when the flexibility needed to deliver them must still be secured from voluntary participants.

\section{Problem Formulation}\label{sec:formulation}

A building operator coordinates advance DR commitments, arrival-time negotiation, and real-time EV charging. A deeper commitment earns more capacity revenue but increases penalty exposure. After committing, the operator offers users compensation for changes to their departure requirements and schedules charging under the agreements they accept. The commitment changes the value of flexibility, while anticipated flexibility changes the appropriate commitment. Recurring visits and monthly demand charges carry the consequences of charging into later decisions.

\subsection{Decisions and Physical Model}\label{sec:spec}

The billing cycle contains $\mathcal{T}$ timesteps, $\mathcal D$ days, with DR events on $\mathcal D^{\mathrm{DR}}\subseteq\mathcal D$. Each time step $t\in\mathcal T$ is of length $\Delta t=15$ minutes. Each user $v\in\mathcal V$ arrives multiple times over the billing cycle across $\mathcal K_v$ sessions. We use $v\in \mathcal{V}$ to refer to both the user and their EV. The user has one persistent identity which links their EV SoC charge and usage over multiple sessions $k\in\mathcal K_v$. The EV of user $v$ has capacity $E_{\mathrm{cap}}(v)$.

\begin{assumption}[Arrivals and Assignments]\label{ass:assign}
An arrival without a free charger does not participate. Assignments are fixed for any attached EV and are on a first-come, first-served basis. Each EV connects once per session, on arrival, and stays connected until departure; it can charge or discharge only while connected.
\end{assumption}
\paragraph{Advance DR commitment.} The operator has a registered baseline power use, $\Phist$, for DR events.  For an event on day $d$, the operator chooses a DR commitment $q_d=\Phist-\PDR\in\Q_d \subseteq[0,\Phist]$, which determines the firm service level (FSL) $\PDR$ at the notification lead time $\tau$. A larger DR commitment $q_d$ means a lower FSL. Let $P_t$, defined later, be the power draw from the grid, and $\TDR$ be the event window. Then DR capacity revenue $\Cinc$ and the DR penalty $\Cpen$ for exceeding FSL are
\begin{align}
\Cinc(q_d) &= \KDR q_d, \label{eq:inc}
& \Cpen(q_d) &= \KFSL\sum_{t\in\TDR}\sigma_t\Delta t, \\
&& \sigma_t &= \max(0, {P_t-\PDR}) \label{eq:pen}
\end{align}
The revenue is fixed at the notification time, while the penalty depends on meeting the FSL during the event $\TDR$. We treat $\Phist$ as fixed and exogenous during evaluation, so charging decisions cannot inflate the baseline used for DR settlement.
\paragraph{User negotiations.} Each EV, upon arriving at the operator's V2B site, sets the arrival time $\tarr(v,k)$ and arrival energy $\Earr(v,k)$. The user requests, $\theta^{\mathrm{req}}_{v,k}=(\Ereq(v,k),\treq(v,k))$, specifying departure energy and time. This is separate from the departure energy $\Edep$. Upon receiving the request, the operator provides a negotiation menu containing $L+1$ options, $\theta^l_{v,k}$, indexed by $l$. Option $\theta^l$ allows an energy reduction of at most $\Delta e^l_{\max}$, within user and battery minimum limits, a departure delay of at most $\Delta t_l^{\max}$, and the charging cost $\zeta^l_{v,k}$ for that option. The option at $l=0$ contains the cost for the user's exact request. Additionally, the menu provides an option to reject and not charge at all, and it does not stop the users from negotiating in future sessions. Let $\mathcal A$ denote the sessions which are not rejected. Thus, the selected option is $\theta_{v,k}=(\Eneg(v,k),\tdep(v,k), \zeta^l_{v,k})$, where $\Eneg=\Ereq(v,k)-\Delta e^l_{v,k}$ and $\tdep = \treq(v,k)+\Delta t^l_{v,k}$, and is valid only for EV $v$'s current session $k$, connected during $\mathcal T_{v,k}$.

\begin{assumption}[Session commitment]\label{ass:stay}
A user who accepts an option stays until the agreed departure time.
\end{assumption}
\paragraph{Charging and carried-over energy.} Charger type $c\in\mathcal C$ has $N_c$ units and charging rate limits $[r^c_{\min},r^c_{\max}]$, with $r^c_{\min}<0$ only for bidirectional chargers. Each charger has a common efficiency rating $\eta$, and the charging or discharging rate $r_t^v$ of EV $v$ must keep its energy within
$\Emin(v)\le E_t(v)\le\Emax(v)$. The assignment $m_t(v)\in\mathcal C\cup\{\varnothing\}$ gives the charger of EV $v$, whose limits apply to $r_t^v$; an EV that is not connected has $m_t(v)=\varnothing$ and $r_t^v=0$. EV energy $E_t(v)$ is measured in kWh, and the charging rate updates the EV SoC, as
\begin{align}
E_{t+1}(v)&=E_t(v)+
\begin{cases}
\eta r_t^v\Delta t, & r_t^v \ge 0 \\
\frac{r_t^v}{\eta}\Delta t, & r_t^v < 0
\end{cases}\label{eq:socdyn}
\end{align}
where negative rates discharge the battery. With building-only load $b_t$, the total power draw from the grid at time $t$ is
\begin{equation}\label{eq:power}
P_t=b_t+\sum_{v\in\mathcal V} r_t^v,\qquad P_t\ge0,
\end{equation}
where $P_t\geq 0$ prevents power export to the grid.

The EV SoC is tracked persistently across sessions, with only the first arrival energy being an exogenous input. After that, the EV SoC is based on Eq.~\ref{eq:socdyn} and the independent off-site use $\Eext$, as
\begin{equation}\label{eq:external}
\Earr(v,k+1)=\Edep(v,k)-\Eext(v,k).
\end{equation}
Off-site usage can include charging at other locations besides the operator. All off-site costs are excluded from the problem.

\begin{assumption}[Exogenous off-site use]\label{ass:ext}
Off-site use $\Eext(v,k)$ is independent of building decisions. Replacement purchases may depend on service received. Charge above the agreed requirement is free to the user and is not announced in advance.
\end{assumption}

\subsection{Costs and Participation}\label{sec:costs}

\paragraph{Operating Bill.}
We split the electricity bill into two parts: (i) the operating bill, covering energy and demand charges, DR penalty on a set FSL, and penalty of SoC shortfall; (ii) the net bill, including the operator cost, DR revenue and user payments. The split is designed to allow user utility calculation.

The energy cost, based on the time-of-use price $\KE$, at each interval $t$ is $\Phi_t^e=\KE P_t\Delta t$. The monthly demand charge is over pre-defined peak periods $\Tpeak\subseteq\mathcal T$, and is set as
$\Phi^d=\KDC\max_{t\in\Tpeak}P_t$.
Additionally, each EV session $k \in \mathcal{K}_v$ can incur a penalty $\KSOC$ on departure SoC shortfall using
\begin{equation}\label{eq:short}
o_k^v = \max(0, \Eneg(v,k)-\Edep(v,k)).
\end{equation}
Thus, the operating bill is
\begin{align}
\label{eq:jop}
\Jop ={} \sum_{t\in\mathcal T}\Phi_t^e+\Phi^d
  +\KSOC\sum_{(v,k)\in\mathcal A}o_k^v
  +\sum_{d\in\mathcal D^{\mathrm{DR}}}\Cpen(q_d),
\end{align}

\paragraph{User choice and cost.}
The energy charge $e_k^v$ and user incentive $s_k^v$ determine the user payment to the site $\zeta^l_{v,k}=e^l_{v,k}-s^l_{v,k}$. The charging cost excludes any free overcharge beyond the negotiated SoC.
Each user has a private flexibility type $f(v)=(f_1(v),f_2(v))$, representing their marginal inconvenience from reducing requested energy and delaying departure, respectively. For option $l$, the inconvenience is $I^l_{v,k}=f_1(v)\Delta e^l_{v,k} +f_2(v)\Delta t^l_{v,k}$. The value of option $\theta^l_{v,k}$ relative to external charging is $Y^l_{v,k}=\zeta^{\mathrm{ext}} -(\zeta^l_{v,k}+I^l_{v,k})$, where $\zeta^{\mathrm{ext}}$ is the reference external charging cost.
We model user choice using a multinomial logit model~\cite{demaris1992logit}, with rejection as an outside option having zero relative utility. The probability of selecting option $l$ is $P^l_{v,k} = \frac{\exp(\beta Y^l_{v,k})} {1+\sum_{j=0}^{L}\exp(\beta Y^j_{v,k})}$ where $\beta>0$ controls choice sensitivity. The rejection probability is $P^{\mathrm{rej}}_{v,k} = 1/(1+\sum_{j=0}^{L}\exp(\beta Y^j_{v,k}))$. The user's decision is sampled from the resulting categorical distribution:
\begin{equation}\label{eq:user_logit}
\hat l_{v,k} \sim \text{Categorical} \left(P^0_{v,k},\ldots,P^L_{v,k}, P^{\mathrm{rej}}_{v,k}\right).
\end{equation}
The selected agreement is $\theta_{v,k}=\theta^{\hat l_{v,k}}_{v,k}$ if a negotiated option is chosen. Otherwise, the user rejects the menu. The flexibility weights remain private and are never revealed to the operator.

\begin{assumption}[Fixed user flexibility]\label{ass:myopic}
The user flexibility types remain fixed across sessions, unaffected by past negotiations.
\end{assumption}

\paragraph{Net Bill.} The objective of the problem is to minimize the net operator bill, which includes the operating cost, the DR incentive, and the user payments,
\begin{equation}
\min \Jnet={}\Jop-\sum_{d\in\mathcal D^{\mathrm{DR}}}\Cinc(q_d)
-\sum_{(v,k)\in\mathcal A}\zeta_{v,k}.\label{eq:jnet}
\end{equation}

\subsection{Joint Sequential Optimization}\label{sec:pseq}

Let $\Psi$ denote the joint distribution of uncertain building load, EV arrivals and initial energy, user requirements and private flexibility types, off-site energy use, and DR events. While these inputs are exogenous, accepted negotiations, subsequent EV energy, and operating costs depend on the operator's decisions. Policies use observed states and conditional forecasts, without access to private user types or true future inputs.

The set of online policies $\pi=(\piDR,\pineg,\pich)$ selects DR commitments, negotiation menus, and charging rates at their respective decision epochs to minimize expected net cost:
\begin{equation}\label{eq:pseq}
\Pseq:\qquad J^\star=\min_{\pi\ \mathrm{causal}}\E_\Psi[\Jnet^\pi].
\end{equation}
The decisions are coupled, where commitments affect the value of flexibility, accepted agreements constrain charging, and charging changes the energy and peak-demand state inherited by future decisions.

The policies share the information state
\begin{equation}\label{eq:state}
\begin{aligned}
x_t=\bigl(&t, \{E_t(v),\theta_{v,k}\}_{v\in\mathcal V},m_t,\pmaxpast, \{q_d,\mathcal T_d^{\mathrm{DR}}\}_d,b_t\bigr),
\end{aligned}
\end{equation}
where $\mathcal V$ contains all EVs, past and currently connected, $m_t$ records charger assignments, $\pmaxpast$ is the recorded monthly peak. The state also records active DR commitments, event windows, and building load. The exogenous-input model preserves the assumption that arrivals and underlying energy needs are independent of building load and past charging, and is confirmed with the operator. The appendix gives the full information state and Bellman recursion.

\section{Online Solution Approach}\label{sec:approach}

PACT approximates $\Pseq$ using three policies coordinated through shared state and subsequent decisions. The commitment policy $\piDR$ anticipates negotiation and charging outcomes when selecting an FSL. Given this commitment, $\pineg$ values flexibility using forecast charging costs. Finally, $\pich$ controls charging under accepted agreements and outstanding commitments, updating the energy available for subsequent visits. This coordination avoids jointly optimizing all future decisions.
\paragraph{Commit then deliver (\Pcd).} For fixed negotiation and charging policies $\pi'=(\pineg,\pich)$, the operator selects the DR commitment by balancing commitment revenue against the expected cost of subsequent decisions and DR penalty:
\begin{equation}\label{eq:pcd}
q_d^\star\in\arg\min_{q\in\Q_d}
\left[-\Cinc(q)+V^{+,\pi'}(x;q)\right],
\end{equation}
where $V^{+,\pi'}$ represents the expected remaining net cost under policy $\pi'$, excluding the current DR revenue, capturing subsequent negotiations, charging, user charging cost, and future commitments. PACT approximates this value using counterfactual simulation rollouts and a learned commitment model. The appendix defines the separate perfect-information benchmark $\Porc$.

\subsection{Shared Monte Carlo Model Predictive Control (MC-MPC)}\label{sec:template}

At each decision epoch, MC-MPC draws scenarios $\psi^{(1)},\ldots,\psi^{(|\mathcal F|)}$ from the conditional forecast model $\hat\Psi(\cdot\mid x)$ and solves
\begin{equation}\label{eq:saa}
\min_{a,\{u^{(j)}\}}\ \frac{1}{|\mathcal F|}\sum_{j=1}^{|\mathcal F|}C\bigl(a,u^{(j)};\psi^{(j)}\bigr)
\quad\text{s.t. $a$ common to all $j$},
\end{equation}
using sample-average approximation~\cite{shapiro2021lectures}. The current action $a$ is shared across scenarios, while future actions $u^{(j)}$ adapt to sampled outcomes under the dynamics and constraints of Section~\ref{sec:spec}. For negotiation, user responses are evaluated conditional on the offered options. Only the current action is executed before replanning with new observations. Algorithm~\ref{alg:pact} summarizes how the three policies operate at commitment, arrival, and charging epochs.

\begin{algorithm}[t]
\small
\caption{Coordinated commitment, negotiation, and charging}
\label{alg:pact}
\DontPrintSemicolon

\KwIn{Initial state $x_0$, forecast scenarios $\mathcal F$,
trained commitment predictor, and policies $\pineg,\pich$}
\KwOut{DR commitments, accepted agreements, and EV charging actions}

\ForEach{event $e$ at time $t \in \mathcal{T}$}{

    Update $x_t$ using observations and completed physical transitions\;

    \If{$e$ is a notification for an uncommitted DR event $d$}{
        Construct $\phi_d(x_t)$ from state, event terms, and $\mathcal F$\;
        Evaluate $\hat y(q,x_t)$ for $q\in\Q_d$ and select
        $q_d$ using Eq.~\eqref{eq:dflrule}
        ($q_d=0$ if $\Phist=0$)\;
        Record $\PDR=\Phist-q_d$ in $x_t$\;
    }

    \If{$e$ is the arrival of EV $v$ for session $k$}{
        Initialize menu $\mathcal M_v\gets\emptyset$\;

        \For{$l\gets 0$ \KwTo $L$}{
            Set $\Delta e^l_{v,k} \in [0, \Delta e^l_\text{max}$], $\Delta t^l_{v,k} \in [0, \Delta t^l_\text{max}]$, and horizon $H_{\text{neg}}$ using Eq.~\eqref{eq:ask}\;

            Compute $\zeta^l_{v,k}$ using Eq.~\eqref{eq:pactcredit}\;

            $\theta^l_{v,k}\gets
            \bigl(
            \Ereq(v,k)-\Delta e^l_{v,k},
            \treq(v,k)+\Delta t^l_{v,k},
            \zeta^l_{v,k}
            \bigr)$\;

            $\mathcal M_{v,k}\gets
            \mathcal M_{v,k}\cup\{\theta^l_{v,k}\}$\;
        }

        Receive driver choice $\theta_{v,k}$ using
        Eq.~\eqref{eq:user_logit}\;

        \eIf{$\theta_{v,k}\neq\mathrm{reject}$}{
            Record agreement and payment in $x_t$\;
        }{
            Record rejection and exclude the visit\;
        }
    }

    \If{$e$ is a charging-control epoch (any connected EVs)}{
        $\{r_t^v\} \gets$ Solve Eq.~\eqref{eq:saa} jointly for connected EVs under $\pich$ over horizon $H_{\mathrm{ch}}$\;
        $\{\tilde r_t^v\}\gets
        \text{headroom fill}(\{r_t^v\},x_t,\pmaxpast)$\;
        Apply $\{\tilde r_t^v\}$
        using Eq.~\eqref{eq:socdyn}\;
        Compute grid power $P_t$ using Eq.~\eqref{eq:power}\;

        $\pmaxpast\gets\max\{\pmaxpast,P_t\}$\; if $t \in \mathcal T^{\text{peak}}$
    }
}
\end{algorithm}

\subsection{Real-Time Charging}\label{sec:exec}

The charging policy $\pich$ acts every $\Delta t$ using MC-MPC over horizon $H_{\mathrm{ch}}$. At each step, it observes the current state $x_t$ and jointly selects charging rates $r_t^v$ for connected EVs using Eq.~\eqref{eq:saa}. The optimization incorporates two decisions made earlier: the fixed DR commitment from $\piDR$ and the accepted departure requirements from $\pineg$. The commitment determines the FSL against which delivery penalties are assessed, while negotiated agreements determine departure times and required SoCs. The controller balances these obligations against energy costs, monthly demand charges, battery wear, and departure shortfalls under Eq.~\eqref{eq:jnet}. For future sampled arrivals, it assumes the original requests $\theta^\text{req}_{v,k}$, rather than relying on unconfirmed flexibility. Thus, charging adapts to realized participation while attempting to deliver the previously promised DR reduction.

The controller retains each EV's energy across sessions rather than resetting its SoC at departure. Charging and discharging determine $E^\mathrm{dep}(v,k)$, which, together with off-site use, determines the energy available at the next arrival through the inter-visit energy balance. The MC-MPC scenarios propagate these transitions for returning EVs within $H_{\mathrm{ch}}$. The running monthly peak is also retained in $x_t$. Consequently, discharging to meet a fixed DR commitment can increase charging needs on subsequent visits, while storing additional energy can reduce future charging costs or support later DR delivery. Beyond the planning horizon, these effects persist through the state.

After solving the MC-MPC problem, the controller applies a headroom fill to use charging headroom below the running monthly peak $\pmaxpast$. Given the planned rates $r_t^v$, the available headroom is $h_t = max(0, \pmaxpast - P_t).$
When $h_t>0$, this headroom is shared equally among connected EVs eligible for additional charging, subject to charger power and battery energy limits. The refined rates, for all eligible EVs $v \in \mathcal V^{\text{fill}}_t$ are,
\begin{equation}\label{eq:fill_refine}
\tilde r_t^v = r_t^v +
\min\left\{
\frac{h_t}{|\mathcal V^{\text{fill}}_t|},
(\frac{\Emax(v) - E_t(v)}{\Delta t} + r_t^v)
\right\}
\end{equation}
For bidirectional chargers, the refinement may charge above the agreed departure requirement, up to $\Emax(v)$. This additional energy is provided without any cost to the user and can be discharged later to reduce grid demand or support DR commitments. For unidirectional chargers, the refinement is limited to the agreed energy requirement. Following Assumption~\ref{ass:ext}, additional charging does not alter exogenous off-site energy use. Headroom fill avoids increasing the recorded demand peak, but may
increase energy charges and DR penalties. These effects are included in the net cost. The algorithm and more details are provided in the appendix.

\subsection{User Negotiation at Arrival}\label{sec:menu}

The option generation policy $\pineg$ acts at EV $v$'s arrival at session $k$, receives the user's request $\theta^{\mathrm{req}}_{v,k}$, and returns a menu $\mathcal{M}_{v,k}$ with $L$ options $\theta^l_{v,k}$ of departure SoC, time, and charging cost, including an option to reject, besides the user's own requirement $\theta_v^{\text{req}}$, totalling $L+1$ options. The user selects one option $\theta_{v,k}$. The controller reads the selected DR commitment $q_d$, the SoCs of the already connected EVs $E_t \forall v \in \mathcal{V}$, and the past building load peak $\pmaxpast$.
\paragraph{Option generation.} As discussed in Section~\ref{sec:spec}, option index $l$ permits a departure delay of at most $\Delta t_{\max}^l$ and a SoC reduction of
\begin{equation}\label{eq:caps}
\overline{\Delta e}_l=\min\bigl\{\Delta e_{\max}^l,\ \max(0, {\Ereq-\Earr})\bigr\}.
\end{equation}
The second term keeps the negotiated energy higher than the arrival energy. The delivered energy is controlled through Eq.~\eqref{eq:short}, and is dependent on the charging policy $\pich$. While solving, the operator does not observe the user's flexibility weights.
For each option, \pineg solves Eq.~\eqref{eq:saa} over $H_{\mathrm{neg}}$ within the SoC and departure deviation limits of each option, across a common set of future sampled scenarios:
\begin{equation}\label{eq:ask}
\begin{split}
(\Delta e^l_{v,k},\Delta t^l_{v,k})\in{}&\argmin_{\substack{0\le\Delta e\le\overline{\Delta e}_l\\0\le\Delta t\le\Delta t_{\max}^l}} \ \min_{a,\{u^{(j)}\}}\frac1{|\mathcal{F}|}\sum_{j=1}^{|\mathcal{F}|}C\bigl(a,u^{(j)};\psi^{(j)}\bigr)\\
\end{split}
\end{equation}
Here, option $l$ offers the agreement $\theta^l_{v,k}=(\Ereq-\Delta e^l_{v,k},\ \treq+\Delta t^l_{v,k})$.
\paragraph{Pricing rule.} The cost of an option is defined as the difference between including the user and excluding them~\cite{sen2026consent}.
Let $\theta_{\setminus {v,k}}$ denote earlier agreements and $\hat\theta_{\setminus {v,k}}$ denote future agreements, which cover uncertain arrivals, requirements, and flexibility. To find the user's perceived utility to the operator, we find the effect of the user's choice on the operating cost $\Jop$ as it contains the energy, demand cost, and the DR penalty, under an already fixed DR commitment from $\piDR$. This allows the operator to understand how much a choice influences the electricity bill and DR penalty:
\begin{equation}\label{eq:U}
\begin{split}
U(\theta_{v,k})=\E_{\hat\theta_{\setminus {v,k}}}\bigl[
\Jop(\theta_{\setminus {v,k}},\hat\theta_{\setminus {v,k}})-\Jop(\theta_{\setminus {v,k}},\theta_{v,k},\hat\theta_{\setminus {v,k}})
\bigr].
\end{split}
\end{equation}
Let $\Delta C_{\mathrm{DR}}^l$ and $\Delta C_{\mathrm{DC}}^l$ denote the change in DR penalty and demand charge, respectively, from $U(\theta_{v,k})$. Additionally, the operator repays the user $\Kbatt$ per kWh of battery discharge, tracked by $\chi^l_{v,k} =\sum_{t\in\mathcal{T}_{v,k}}\min(0,r_t^v\Delta t)$. User $v$'s energy bill and perceived utility define the charging cost at session $k$ at option index $l$ as $\zeta^l_{v,k}$.
\begin{equation}\label{eq:pactcredit}
\begin{split}
e^l_{v,k} =\sum_{t\in \mathcal{T}_{v,k}} K_{E,t} r_t^v \Delta t; \  s^l_{v,k}&=\alpha_{\mathrm{DR}}\,\Delta C^l_{\mathrm{DR}} +\alpha_{\mathrm{DC}}\,\Delta C^l_{\mathrm{DC}} - \Kbatt\chi^l_{v,k}\\
\zeta_{v,k}^l&=e^l_{v,k}-s^l_{v,k}.
\end{split}
\end{equation}
Here $\alpha_{\mathrm{DR}}$ scales the forecast DR-penalty saving, and $\alpha_{\mathrm{DC}}$ scales the monthly demand-charge saving to a per-day level.
If $\alpha_{\mathrm{DR}}\leq 1$ and $\alpha_{\mathrm{DC}}\leq 1$, then $\alpha_{\mathrm{DR}} \Delta C^l_{\text{DR}} + \alpha_{\mathrm{DC}} \Delta C^l_{\text{DC}} \leq U(\theta_{v,k})$.
Therefore, the option indexed by $l$ for user $v$ at session $k$ is $\theta^l_{v,k} = (\Ereq(v,k)-\Delta e^l_{v,k}, \treq(v,k) + \Delta t^l_{v,k}, \zeta^l_{v,k}$), containing the deviated SoC and departure time and the charging cost.

\subsection{Advance DR Commitment}\label{sec:commit}

At notification time $\tau$ for DR event on day $d$, the DR commitment policy \piDR chooses a promised reduction $q_d\in\Q_d\subseteq[0,\Phist]$ and fixes the FSL at $\PDR=\Phist-q_d$. We select this commitment using a learned estimate of its net-cost consequences under the negotiation and charging policies $\pi'=(\pineg,\pich)$. Although their rules remain fixed, their offers and charging
actions respond to the commitment and to users' choices.

We use a state-conditioned cubic regression with ridge regularization to predict the net-cost difference between a candidate commitment and the default. Its coefficients depend on observed state and forecast features, allowing the response to DR commitment changes to vary with operating conditions. For training, we compare complete episode simulations using default commitments with simulations that change only one event's commitment. The default is no reduction, $q_0=0$, so the default FSL is $\Phist$. The net-cost differences provide regression targets that include subsequent negotiation, user cost, charging, and energy carried between visits. Following the motivation of decision-focused learning~\cite{wilder2019melding}, we select the regularization strength and selection threshold by held-out decision costs. The regression coefficients minimize squared prediction error with an $\ell_2$ penalty.

At notification, the predictor uses observed state summaries, announced DR terms, sampled future loads and EV sessions, and two preliminary FSL estimates obtained with fixed EV requirements and with building load alone. Let $\hat y(q,x)$ denote the predicted net-cost difference from the default $q_{0}$, with $\hat y(q_{0},x)=0$. The operator selects
\begin{equation}\label{eq:dflrule}
q_d=
\begin{cases}
\arg\min_{q\in\Q_d}\hat y(q,x)
& \text{if }\min_{q\in\Q_d}\hat y(q,x)<-\epsilon,\\
q_{0} & \text{otherwise,}
\end{cases}
\end{equation}
where $\epsilon\geq0$ is a switching margin selected, together with the regularization strength, by leave-one-episode-out validation on commitment costs. This rule retains the default when predicted savings are insufficient. It does not provide a calibrated guarantee under distribution shift. For $\Phist=0$, we set $q_d=0$. The selected FSL remains fixed while subsequent negotiation and charging adapt to it. The appendix specifies the features, regression, and offline training and online inference procedures.

\section{Experimental Setup}\label{sec:setup}
\providecommand{\est}[1]{\textcolor{black}{#1}}
\begin{table}[tbp]
\centering
\caption{Comparison of policies for three coupled subproblems. Each group replaces one of PACT's policies. Net cost follows Eq.~\ref{eq:jnet}: Net = Elec. Bill $-$ DR rev. $+$ DR pen. $-$ User cost, as mean $\pm$ standard deviation across episodes. $\Delta$Net is relative to PACT. Elec. Bill is energy and demand charges; User cost is the net payment from users to the building (negative when users are paid); \$/kWh is the user price per kWh delivered; Rej.\,\% is the share of rejected offers; FSL\,\% is the share of 15-minute DR intervals with $P_t \leq \PDR$, regardless of the size of the exceedance. Rows 0b--0c report net cost only. Oracles are in the appendix.}
\label{tab:full}
\small
\setlength{\tabcolsep}{2pt}
\fitbox{%
\begin{tabular}{@{}rlrr|rrrr|rrr@{}}
\toprule
& & & &
\multicolumn{4}{c}{Components of Net Cost}
& \multicolumn{2}{c}{User Metrics} & \\
\cmidrule(lr){5-8}\cmidrule(lr){9-10}
\# & Policy
& \textbf{Net\,$\downarrow$}
& \textbf{$\Delta$Net \%\,$\downarrow$}
& Elec. Bill\,$\downarrow$
& DR rev.\,$\uparrow$
& DR pen.\,$\downarrow$
& User cost\,$\downarrow$
& \$/kWh\,$\downarrow$
& Rej.\,\%\,$\downarrow$
& FSL\,\%\,$\uparrow$ \\
\midrule

\multicolumn{11}{@{}l}{\textit{Reference: building only, no EVs}} \\
0a & No DR program
& 9,146\,$\pm$\,504
& +97.4\%
& 9,146\,$\pm$\,504
& --
& --
& --
& --
& --
& -- \\
0b & DR, PACT commitments
& 8,142 & +75.7\% & -- & -- & -- & -- & -- & -- & -- \\
0c & DR, oracle commitments
& 7,981 & +72.3\% & -- & -- & -- & -- & -- & -- & -- \\
\midrule

1 & PACT, $\alpha_{\mathrm{DR}}=0.5$,
$\alpha_{\mathrm{DC}}=1/22$
& \textbf{4,633\,$\pm$\,597}
& --
& 10,553\,$\pm$\,622
& \textbf{5,739\,$\pm$\,439}
& 760\,$\pm$\,447
& 941\,$\pm$\,74
& 0.148
& 8.6\,$\pm$\,1.0
& 35.3\,$\pm$\,17.1 \\
\midrule

\multicolumn{11}{@{}l}{\textit{Charging policy replaced}} \\

2 & Uncontrolled charging
& \est{6,408\,$\pm$\,643}
& \est{+38.3\%}
& \est{10,828\,$\pm$\,611}
& \est{5,047\,$\pm$\,464}
& \est{1,625\,$\pm$\,460}
& \est{998\,$\pm$\,74}
& \est{0.148}
& \est{8.6\,$\pm$\,1.0}
& \est{28.1\,$\pm$\,14.1} \\

3 & Least Laxity First (LLF)~\cite{lee2021acn}
& \est{5,618\,$\pm$\,832}
& \est{+21.3\%}
& \est{10,570\,$\pm$\,646}
& \est{5,309\,$\pm$\,455}
& \est{1,298\,$\pm$\,441}
& \est{941\,$\pm$\,74}
& \est{0.148}
& \est{8.6\,$\pm$\,1.0}
& \est{30.8\,$\pm$\,15.0} \\

4 & PACT, free charging (no menu)~
\cite{bitar2012deadline,badanidiyuru2012learning, diaz2026open}
& 5,961\,$\pm$\,729
& +28.7\%
& 10,557\,$\pm$\,636
& 5,755\,$\pm$\,445
& 1,160\,$\pm$\,612
& 0
& 0.000
& --
& 28.0\,$\pm$\,13.5 \\

5 & PACT, $H_{\mathrm{ch}}=2$ days, without fill
& 4,897\,$\pm$\,631
& +5.7\%
& 10,579\,$\pm$\,614
& 5,221\,$\pm$\,242
& 521\,$\pm$\,262
& 982\,$\pm$\,76
& 0.161
& 8.5\,$\pm$\,0.9
& 35.6\,$\pm$\,16.6 \\

6 & PACT, $H_{\mathrm{ch}}=1$ day, with fill
& 4,761\,$\pm$\,590
& +2.8\%
& 10,529\,$\pm$\,615
& 5,229\,$\pm$\,254
& 442\,$\pm$\,205
& 981\,$\pm$\,74
& 0.155
& 8.7\,$\pm$\,1.0
& 43.2\,$\pm$\,14.4 \\

7 & PACT, $H_{\mathrm{ch}}=1$ day, without fill
& 4,885\,$\pm$\,639
& +5.4\%
& 10,567\,$\pm$\,620
& 5,228\,$\pm$\,242
& 510\,$\pm$\,256
& 964\,$\pm$\,77
& 0.159
& 8.9\,$\pm$\,0.9
& 37.9\,$\pm$\,17.2 \\

\midrule
\multicolumn{11}{@{}l}{\textit{Negotiation policy replaced}} \\

8 & Posted menu~
\cite{bitar2012deadline,badanidiyuru2012learning,singer2013pricing}
& 5,549\,$\pm$\,665
& +19.8\%
& 10,594\,$\pm$\,607
& 5,246\,$\pm$\,242
& 1,219\,$\pm$\,436
& 1,018\,$\pm$\,75
& 0.168
& 10.5\,$\pm$\,1.0
& 24.3\,$\pm$\,13.0 \\

9 & Single option + reject~\cite{bae2021inducing}
& 5,641\,$\pm$\,572
& +21.8\%
& 10,472\,$\pm$\,585
& 5,249\,$\pm$\,245
& 166\,$\pm$\,83
& $-$252\,$\pm$\,156
& $-$0.042
& 8.8\,$\pm$\,0.9
& 58.0\,$\pm$\,13.3 \\

10 & Uniform share, $\alpha=1$
& 5,217\,$\pm$\,534
& +12.6\%
& 10,491\,$\pm$\,582
& 5,252\,$\pm$\,246
& 171\,$\pm$\,97
& 193\,$\pm$\,154
& 0.032
& 8.7\,$\pm$\,1.5
& 58.1\,$\pm$\,15.2 \\

11 & Contract menu, SoC only~
\cite{rahman2023v2g,muthirayan2019dr}
& 4,896\,$\pm$\,637
& +5.7\%
& 10,565\,$\pm$\,600
& 5,253\,$\pm$\,239
& 554\,$\pm$\,341
& 970\,$\pm$\,77
& 0.159
& 8.6\,$\pm$\,1.4
& 37.1\,$\pm$\,21.4 \\

12 & Fixed price, no rejection
& 4,897\,$\pm$\,557
& +5.7\%
& 10,592\,$\pm$\,613
& 5,253\,$\pm$\,238
& 635\,$\pm$\,232
& 1,077\,$\pm$\,81
& 0.172
& --
& 31.9\,$\pm$\,15.0 \\

\midrule
\multicolumn{11}{@{}l}{\textit{DR commitment policy replaced}} \\

13 & MC-MPC~\cite{shapiro2021lectures}
& 4,792\,$\pm$\,577
& +3.43\%
& 10,578\,$\pm$\,619
& 5,256\,$\pm$\,255
& 444\,$\pm$\,206
& 974\,$\pm$\,70
& 0.154
& 8.7\,$\pm$\,1.0
& 42.4\,$\pm$\,14.4 \\

14 & Deterministic LP~\cite{thran2025reserve}
& 4,852\,$\pm$\,569
& +4.7\%
& 10,562\,$\pm$\,596
& 5,152\,$\pm$\,264
& 407\,$\pm$\,278
& 965\,$\pm$\,74
& 0.158
& 8.7\,$\pm$\,1.4
& 47.2\,$\pm$\,19.7 \\

15 & $\mathrm{CVaR}_{0.9}$~
\cite{thran2025reserve,khezeli2018risk}
& 5,483\,$\pm$\,510
& +18.3\%
& 10,505\,$\pm$\,588
& 4,202\,$\pm$\,254
& 184\,$\pm$\,140
& 1,004\,$\pm$\,78
& 0.164
& 9.1\,$\pm$\,1.5
& 65.2\,$\pm$\,10.7 \\

16 & Robust (worst-case scenario)~
\cite{thran2025reserve}
& 5,555\,$\pm$\,482
& +19.9\%
& 10,505\,$\pm$\,587
& 4,126\,$\pm$\,253
& 181\,$\pm$\,152
& 1,005\,$\pm$\,78
& 0.165
& 9.2\,$\pm$\,1.5
& 66.1\,$\pm$\,11.5 \\

17 & PACT, no future user flexibility~
\cite{bertsekas1997rollout}
& 4,806\,$\pm$\,591
& +3.7\%
& 10,565\,$\pm$\,602
& 5,225\,$\pm$\,263
& 425\,$\pm$\,254
& 959\,$\pm$\,74
& 0.157
& 8.6\,$\pm$\,1.4
& 44.7\,$\pm$\,18.2 \\

18 & PACT, free future user flexibility~
\cite{bertsekas1997rollout}
& 4,817\,$\pm$\,586
& +4.0\%
& 10,565\,$\pm$\,605
& 5,198\,$\pm$\,254
& 410\,$\pm$\,259
& 960\,$\pm$\,74
& 0.157
& 8.6\,$\pm$\,1.4
& 44.1\,$\pm$\,16.9 \\

\bottomrule
\end{tabular}%
}
\end{table}

\providecommand{\est}[1]{\textcolor{blue}{#1}}
\begin{table}[tbp]
\centering
\caption{Ablations of PACT.}
\label{tab:ablate}
\small
\setlength{\tabcolsep}{3pt}
\fitbox{%
\begin{tabular}{@{}rlrr@{}}
\toprule
\# & Policy & Net\,$\downarrow$ (mean\,$\pm$\,std) & $\Delta$Net vs PACT, \% ,$\downarrow$ \\
\midrule
1 & PACT & 4,633\,$\pm$\,597 & -- \\
2 & $-$ no persistence & 4,802\,$\pm$\,558 & +3.6\% \\
3 & $-$ no rejection & 4,963\,$\pm$\,521 & +7.1\% \\
4 & $-$ no negotiation/flexibility & 5,754\,$\pm$\,625 & +24.1\% \\
5 & $-$ no DR commitment & 9,196\,$\pm$\,521 & +98.4\% \\
\bottomrule
\end{tabular}
}
\end{table}
\paragraph{System and scenarios.} We evaluate PACT on a simulated 15-EV workplace using generative models fitted to industry-provided building-load data and EV telemetry. The site has 15 bidirectional chargers rated at $\pm20$\,kW, serving EVs with 60-kWh batteries. A deterministic simulator~\cite{10595624} enforces charger and site limits, no grid export, and battery energy bounds of 10--90\%, with efficiency $\eta=0.95$ and $\Delta t=15$ minutes. Energy persists across visits through Eqs.~\eqref{eq:socdyn} and~\eqref{eq:external}. Evaluation uses 10 unseen episodes per month from June--September 2024, with requested departure energy of $63\pm21\%$ of capacity. The episodes used to train and validate the commitment model are disjoint from these 40 evaluation episodes. Training and evaluation use 100 generated episodes to supply sampled futures, and each policy is run with two random seeds. Planning horizons are $H_{\mathrm{DR}}=H_{\mathrm{neg}}=1$ day and $H_{\mathrm{ch}}=2$ days. The experiments are run on a 32-core, 4.7 GHz, 128 GB RAM machine.
\paragraph{Tariff and DR.} The time-of-use tariff~\cite{svp2024rates} is \$0.178/kWh during 06:00--22:00 and \$0.137/kWh otherwise, with a monthly demand charge of $\KDC=\$11.67$/kW. DR events follow~\cite{pge2024bip}, with capacity revenue $\KDR=\$13.6$/kW and shortfall penalty $\KFSL=\$6$/kWh. We use a 12-hour notification window rather than the 30-minute BIP window to support single-shot negotiation, consistent with longer-notice DR programs~\cite{pge2024cbp}. We also test on other DR programs to show generalizability. External charging costs $\Kext=\$0.30$/kWh, and battery degradation is $\Kbatt=\$0.05$/kWh discharged.
\paragraph{Forecasting and computation.} EV arrivals, departures, and energy requests are sampled from generative models trained on nearly two years of telemetry. EV schedules are treated as independent of building load and past charging, allowing pre-sampling of future inputs. We use $|\mathcal{F}^{\mathrm{neg}}|=10$ and $|\mathcal{F}^{\mathrm{ch}}|=30$ scenarios. The MC-MPC optimization is solved using HiGHS~\cite{huangfu2018parallelizing}. Forecast models and implementation details are provided in the appendix.
\paragraph{User behavior and negotiation.} We use four user flexibility types from~\cite{sen2026consent}, with private inconvenience weights fixed across visits. Users select options using the softmax choice model~\cite{sen2026consent,bae2021inducing}, with deterministic argmax evaluated as an alternative. Four menu options allow maximum energy reductions of $(0,0,10\%,20\%)$ of capacity and departure delays of $(0,30\,\mathrm{min},2\,\mathrm{h},4\,\mathrm{h})$, plus rejection. Users reject options below their private minimum departure energy. Pricing shares $\alpha_{\mathrm{DC}}=1/22$ of estimated monthly demand-charge savings and $\alpha_{\mathrm{DR}}=0.5$ of DR penalty savings, with sensitivity evaluated over $\alpha_{\mathrm{DR}}\in\{0.05,0.1,0.25,0.5,1,2\}$.
\paragraph{Metrics.} We report monthly operator net cost (Eq.~\eqref{eq:jnet}) as mean $\pm$ standard deviation across evaluation episodes, together with electricity charges, DR revenue and penalties, user payments, user cost per kWh, rejection rate, and the fraction of DR intervals meeting FSL ($P_t\leq\PDR$). Metric definitions are given in Table~\ref{tab:full}. All policies face the same episodes, so we also report paired per-episode differences with 95\% confidence intervals (CIs).
\paragraph{Baselines.} We compare PACT against policies that replace one of its three components while keeping the other two fixed (Table~\ref{tab:full}). The building-only references exclude EVs, without DR (0a) and with DR commitments from PACT (0b) or an oracle (0c), while uncontrolled charging (2) charges EVs at full power for free~\cite{lee2021acn}.

\emph{Charging (3--7).} We compare least-laxity-first (LLF)~\cite{lee2021acn}, smart V2B charging without paid negotiation~\cite{tanguy2016v2b,he2022v2b,sen2026pv2b}, and PACT's charging controller with one- or two-day horizons, with and without the headroom-fill heuristic.

\emph{Negotiation (8--12).} Alternatives include a posted menu with fixed discounts~\cite{bitar2012deadline,badanidiyuru2012learning,singer2013pricing}, a single-option menu with rejection~\cite{bae2021inducing}, uniform sharing of predicted DR and demand-charge savings ($\alpha_{\mathrm{DR}}=\alpha_{\mathrm{DC}}=1$), a contract menu priced using an assumed flexibility distribution~\cite{rahman2023v2g,muthirayan2019dr,fahrioglu2000designing,aid2022dr}, and fixed per-kWh pricing without rejection.

\emph{DR commitments (13--18).} Sample-average MC-MPC~\cite{shapiro2021lectures}, a deterministic mean-forecast LP~\cite{thran2025reserve}, CVaR$_{0.9}$ and worst-case robust optimization~\cite{thran2025reserve,khezeli2018risk}, and MC-MPC variants assuming either no future user flexibility or free future flexibility~\cite{bertsekas1997rollout}, are compared.

\emph{Oracles (19--21).} Perfect-information benchmarks evaluate the value of future knowledge, private user thresholds, and uncompensated flexibility.

\section{Results}\label{sec:results}

The results evaluate PACT across different baselines and its ablations, and show how it responds to handling uncertainty, different DR programs, and input distribution shifts.
\paragraph{Baseline Comparison.} Table~\ref{tab:full} replaces PACT's charging, negotiation, or DR commitment policy one at a time. Commitments are decided within the coupled system, so each row reflects both the replaced policy and the commitments made under it. PACT achieves the lowest net cost among all implementable policies at \$4,633. Replacing its charging policy with uncontrolled charging or LLF increases net cost by 38.3\% and 21.3\%, respectively, while MPC-based planners narrow the gap to 2.8--5.7\%. Simpler negotiation mechanisms increase net cost by 5.7--21.8\%. For DR commitments, MC-MPC is the closest baseline, while deterministic and rollout policies cost 3.7--4.7\% more than PACT. Risk-averse CVaR$_{0.9}$ and robust policies reduce DR penalties but are overly conservative, increasing net cost by 18.3\% and 19.9\%. PACT's user price of \$0.148/kWh is 14\% below fixed-price charging (\$0.172, row 12). Without EVs, DR alone lowers the building's cost from \$9,146 to \$8,142 with PACT's commitments and \$7,981 with an oracle (rows 0a--0c); the remaining reduction to \$4,633 comes from coordinating EVs.
\paragraph{Paired comparison.} On the same episodes, PACT saves \MCsave{} on average against MC-MPC, the strongest commitment baseline (\MCsavepct; 95\% CI \MCsaveci), and costs less in \MCwins{} episodes (Table~\ref{tab:paired}). The paired 95\% CIs also exclude zero for the other baselines. PACT saves \$261--\$380 against combinations of the two best policies from each subproblem. To separate charging and negotiation from commitment choice, we rerun rows 2--12 with PACT's realized commitments; PACT's mean net cost remains 3.2--30\% lower.

\begin{table}[tbp]
\centering
\caption{Mean net cost savings per episode. PACT is compared on the same episodes with MC-MPC and with combinations of the two best policies from each subproblem in Table~\ref{tab:full}.}
\label{tab:paired}
\small
\setlength{\tabcolsep}{3pt}
\begin{tabular}{@{}lrr@{}}
\toprule
Comparison & Saving (\$) $\uparrow$ & 95\% CI \\
\midrule
PACT vs.\ MC-MPC (lower in \MCwins) & 159 & [42, 214] \\
PACT vs.\ top-2 combinations, smallest gap & 261 & [170, 346] \\
PACT vs.\ top-2 combinations, largest gap & 380 & [261, 497] \\
\midrule
PACT, FSL fixed at 10\%, vs.\ MC-MPC & 100 & -- \\
PACT vs.\ MC-MPC, $2\times\KFSL$ (\$12/kWh) & 567 & -- \\
PACT vs.\ MC-MPC, $4\times\KFSL$ (\$24/kWh) & 563 & -- \\
\bottomrule
\end{tabular}
\end{table}
\paragraph{Compliance and penalties.} Part of PACT's saving is additional DR revenue, earned with higher penalties and lower FSL compliance than MC-MPC (35.3\% vs.\ 42.4\%). This metric counts every exceedance, however small: the median miss is 4.2\% of the promised reduction, and both policies meet the 75\% hourly delivery threshold of PG\&E's CBP~\cite{pge2024cbp} 99\% of the time. PACT also has the lowest mean net cost under 5--10\% tolerance bands. Fixing its FSL at 10\% of historical load raises compliance to 49.5\% and still costs \$100 less than MC-MPC. The savings also hold at two and four times the penalty $\KFSL$.
\paragraph{Commitment model.} In leave-one-episode-out validation under R0, defined below, the regression predicts commitment cost changes with $R^2=0.91$. Its mean decision regret against the best per-event candidate in hindsight is \$135 per episode (95\% CI [\$82, \$228]). Ignoring future flexibility or assuming it is free (rows 17--18) costs \$173--\$184 more than PACT.
\paragraph{Ablations.} In Table~\ref{tab:ablate}, removing persistence increases net cost by 3.6\%, showing the value of energy carried across visits, and removing the option to reject increases it by 7.1\%. Removing negotiation increases net cost by 24.1\%, and removing DR commitments nearly doubles it (+98.4\%) as DR revenue disappears. DR participation thus provides the dominant economic value, while persistence and negotiation determine how much of it is realized. With perfect information (see the appendix), net cost falls by 12.6--15.9\%, or 36.2\% with full driver flexibility.
\paragraph{Sensitivity.} We evaluate the impact of changing DR programs and robustness to shifts in user preferences, forecasts, negotiated behavior, and charging requirements.

\paragraph{Changing DR programs.}
Table~\ref{tab:dflregimes} compares commitment policies under three DR settings: \textbf{R0}, with DR commitments notified 24\,h ahead; \textbf{R1}, based on E-BIP~\cite{pge2024bip}, with monthly instead of per-event DR revenue, the same penalty structure, and 12\,h notification; and \textbf{R2}, based on E-CBP~\cite{pge2024cbp}, with monthly capacity nominations, day-ahead notification, and June--September rates of \$6.44, \$17.67, \$23.82, and \$14.92/kW. Under R0, PACT matches the best fixed FSL and improves on MC-MPC. Under R1, where revenue is lower relative to penalties, it is close to the best fixed FSL (20\%) and below MC-MPC. Under R2, it has the lowest net cost of all evaluated commitment policies. A well-chosen fixed FSL is therefore competitive, but the best level changes across programs, and the learned rule adapts to each.

\begin{table}[tbp]
\centering
\caption{Comparing DR commitment policies across DR programs. $\piDR$-specific is the DR policy trained on specific program; $\piDR$-general is trained over all DR programs R0-R2. $\Delta $ Net is against the PACT reference. }
\label{tab:dflregimes}
\small
\setlength{\tabcolsep}{1pt}
\fitbox{%
\begin{tabular}{@{}rlrrrrrr@{}}
\toprule
\# & DR policy & Net\,$\downarrow$ & $\Delta$Net \% & DR rev. $\uparrow$ & DR pen. $\downarrow$ & User cost $\downarrow$ & FSL\,\% $\uparrow$\\
\midrule\multicolumn{8}{@{}l}{\textit{R0 per-event \$13.60/kW}}\\
1 & PACT, $\piDR$-specific & 5{,}904 & -- & 4{,}649 & 695 & 824 & 26.9 \\
2 & PACT, $\piDR$-general  & 5{,}895 & $-$0.2\% & 4{,}656 & 691 & 821 & 25.4 \\
3 & Fixed FSL @ 0.05 & 5{,}904 & 0.0\% & 4{,}649 & 695 & 824 & 26.9 \\
4 & Fixed FSL @ 0.10 & 5{,}913 & +0.2\% & 4{,}404 & 487 & 840 & 41.5 \\
5 & Fixed FSL @ 0.20 & 6{,}112 & +3.5\% & 3{,}915 & 260 & 872 & 64.5 \\
6 & MC-MPC & 6{,}017 & +1.9\% & 4{,}252 & 475 & 858 & 34.8 \\
\midrule\multicolumn{8}{@{}l}{\textit{R1 E-BIP monthly~\cite{pge2024bip}}}\\
7 & PACT, $\piDR$-specific  & 9{,}018 & -- & 1{,}122 & 411 & 842 & 44.5 \\
8 & PACT, $\piDR$-general  & 9{,}155 & +1.5\% & 1{,}164 & 512 & 838 & 39.1 \\
9 & Fixed FSL @ 0.05 & 9{,}308 & +3.2\% & 1{,}245 & 695 & 824 & 26.9 \\
10 & Fixed FSL @ 0.10 & 9{,}138 & +1.3\% & 1{,}180 & 487 & 840 & 41.5 \\
11 & Fixed FSL @ 0.20 & 9{,}017 & 0.0\% & 1{,}048 & 260 & 872 & 64.5 \\
12 & MC-MPC & 9{,}100 & +0.9\% & 753 & 212 & 821 & 52.3 \\
\midrule\multicolumn{8}{@{}l}{\textit{R2 E-CBP~\cite{pge2024cbp}}}\\
13 & PACT, $\piDR$-specific  & 8{,}515 & -- & 1{,}172 & 17 & 888 & 11.6 \\
14 & PACT, $\piDR$-general & 8{,}535 & +0.2\% & 1{,}163 & 18 & 888 & 20.9 \\
15 & Fixed FSL @ 0.05 & 8{,}555 & +0.5\% & 1{,}171 & 26 & 887 & 19.4 \\
16 & Fixed FSL @ 0.10 & 8{,}552 & +0.4\% & 1{,}158 & 24 & 889 & 29.0 \\
17 & Fixed FSL @ 0.20 & 8{,}595 & +0.9\% & 1{,}082 & 22 & 892 & 45.1 \\
18 & MC-MPC & 8{,}567 & +0.6\% & 1{,}014 & 5 & 893 & 28.4 \\
\bottomrule
\end{tabular}
}
\end{table}

\paragraph{Robustness.}
Changes in user preferences change net cost by at most 3.5\%. The main sensitivity is to distribution shift: building-load bias increases cost by 6.8--12.3\% and scenario futures from another month by 29.5\%. This measures mismatched futures across all of PACT's policies, not prediction error in the commitment model alone. PACT retains lower net cost than MC-MPC under every tested shift. When 25\% of users leave one hour early, net cost rises by 3.9\%, while leaving later has negligible effect. Under higher SoC requirements, PACT reduces net cost by 3.8\% relative to paid charging without negotiation. Full results are in the appendix.

\paragraph{Scalability.} With 30 and 60 EVs and chargers, PACT costs 5.9\% and 7.2\% less than a non-negotiating baseline. At 60 EVs, the 95th-percentile times of the three decisions sum to under 5 minutes, within the 15-minute control interval (see the appendix).
\paragraph{Hyperparameters.} Exploration on  $\alpha_{\mathrm{DR}}$ and ($\alpha_{\mathrm{DC}}$) are in the appendix.
\paragraph{Runtime.} The controller solves one program per interval for charging, $L+1$ per arrival for negotiation, and two per event for commitment (with offline rule training). At the set samples per policy, negotiation takes 10.8\,s (median) and 39.6\,s (p95), DR commitment takes 0.2\,s (p95), and charging decisions complete in $1.7$\,s (p95).

\section{Discussion}\label{sec:conclusion}

The central challenge in V2B coordination is that operators must commit to demand reduction before knowing how much flexibility drivers will provide, while its value depends on charging decisions and future EV visits. PACT addresses this dependency by linking decisions across timescales without requiring monolithic optimization. The learned commitment model anticipates downstream negotiation and charging costs. At arrival, MC-MPC evaluates negotiated options against existing DR obligations and future charging costs. During operation, persistence-aware MC-MPC schedules charging while accounting for accepted agreements, energy carried across visits, and monthly peak-demand costs.

Experiments using industry-provided building-load data and EV telemetry demonstrate the economic benefits of coordination. Policy comparisons and ablations show why optimizing commitments, negotiation, and charging independently is insufficient: the value of flexibility depends on outstanding commitments, while its cost extends beyond the current charging session. Thus, flexibility must be evaluated through its long-term contribution to operating costs rather than immediate power reduction alone. PACT optimizes net cost rather than compliance; optimizing commitments under settlement rules that escalate penalties for repeated shortfalls is future work. Limitations are evaluation at a single site, since granular workplace load data are scarce, sensitivity to forecast distribution shifts, and a behavioral model in which drivers do not anticipate future negotiations.

PACT provides a transferable approach to systems where service commitments precede voluntary resource acquisition and current decisions affect future resource availability. Extensions to shared fleets and distributed storage require adapting physical and participation models. Future work will investigate adaptive commitment valuation under distribution shifts and negotiation with forward-looking participants.

\bibliographystyle{plainnat}
\bibliography{reference}

\clearpage
\clearpage
\newpage

\appendix
\section{Extended Related-Work Discussion and Comparison}\label{app:related-comparison}

This appendix expands the literature comparisons, explaining how prior work
connects procurement, participation, and decisions across time. Table~\ref{tab:related-work}
summarizes the named formulations and distinguishes advance delivery obligations from
procurement contracts and commitments to future mechanism rules.

\paragraph{Procurement under uncertain participation.}
A buyer who relies on voluntary suppliers must account for both their private costs and their
responses to offers. Supply-contract auctions jointly determine purchase quantities and
payments, showing that choosing a quantity before procuring it can be
suboptimal~\cite{chen2007supply}. For participants arriving over time, online mechanisms
procure resources through posted prices and bidding under a budget~\cite{badanidiyuru2012learning}.
Related pricing and allocation mechanisms address budget or task-completion
objectives~\cite{singer2013pricing}. These works establish that quantity choice, compensation, and uncertain supply
already belong in a common decision problem. PACT studies a particular additional dependence:
procuring flexibility from a recurring participant can change the resource available when that
participant returns, and this later availability affects the cost of an advance commitment.

\paragraph{Advance obligations and delivery.}
DR mechanisms provide a direct connection between decisions made in advance and service
delivered after uncertainty is resolved. Two-stage mechanisms use advance reports
of consumption and curtailment-cost distributions for planning, followed by reports of realized
conditions for reductions and payments~\cite{satchidanandan2022twostage}. Related formulations procure a reduction target or use
supply-function bids~\cite{li2015supply,muthirayan2019dr}, account for risk when offering reserve
capacity~\cite{thran2025reserve}, and design contracts for responsiveness or compensated
curtailment~\cite{aid2022dr,fahrioglu2000designing}. These mechanisms make delivery incentives
part of advance planning rather than treating participation as an operational afterthought.

For EVs, contract-based V2G operation combines paid discharge rights with day-ahead bidding
and subsequent scheduling, explicitly anticipating uncertain acceptance~\cite{rahman2023v2g}.
This formulation retains
requested charge targets and departure times, and contract payments are independent of the
bidding variables. It does not explicitly link an EV's energy across visits. PACT instead
values changes to charging requirements against the outstanding commitment and the energy
available on later visits, and proposes choosing commitments with those offers in view.

\paragraph{Dynamic incentives and repeated interactions.}
Dynamic mechanisms allow private information to evolve over time and depend on past allocations~\cite{pavan2014dynamic}. They also accommodate agents who become temporarily inaccessible~\cite{cavallo2009persistent}, establishing repeated participation as a mechanism-design concern. Work on limited commitment examines a designer's ability to commit to future mechanisms~\cite{doval2022limited}. PACT's advance commitment instead specifies service owed to an external party. These broader models provide conceptual foundations, but their incentive guarantees do not automatically apply to PACT. Our behavioral model retains each user's private type across visits and assumes that users respond to current offers without strategically anticipating future agreements.

Negotiation-based charging offers credits for accepting less charge or a later departure, valued through forecast savings within a daily problem~\cite{sen2026consent}. Persistent charging approaches account for energy across recurring visits but retain fixed requirements and do not select advance DR commitments~\cite{sen2026pv2b}. These approaches address complementary parts of the problem. PACT coordinates them with commitment selection: outstanding obligations and carried energy determine the value of an agreement, while anticipated agreements influence which commitment to make. It implements this coordination through learned commitment values and online negotiation and charging based on sampled futures and repeated finite-horizon optimization~\cite{shapiro2021lectures}.

\paragraph{Charging control and negotiated flexibility.}
Bidirectional charging makes EV energy available to a building~\cite{kempton2005v2g}, and
charging schedules can reduce energy and demand costs~\cite{he2022v2b,tanguy2016v2b}.
Adaptive charging networks address operation on campus infrastructure~\cite{lee2021acn},
while workplace aggregation connects vehicle flexibility to DR markets~\cite{chen2024workplace}.
On the participation side, deadline-dependent pricing~\cite{bitar2012deadline}, online
auctions~\cite{gerding2011online}, and reservations~\cite{su2025twostage} account for drivers'
preferences and availability. Charging mechanisms can also promise to charge admitted EVs
by their deadlines~\cite{stein2012precommitment}; this is a commitment to the driver rather
than to a utility. Service menus
jointly influence charging choices and schedules~\cite{bae2021inducing}.

CONSENT~\cite{sen2026consent} offers credits for accepting less charge or a later departure,
valued through a share of forecast savings in a daily charging problem. P-V2B~\cite{sen2026pv2b}
plans across recurring visits but does not negotiate paid changes to requirements or select
advance DR commitments. PACT connects these decisions: outstanding obligations and carried
energy determine what an agreement is worth, while expected agreements inform commitment
selection. Its computational approach uses sampled futures and repeated finite-horizon
optimization~\cite{shapiro2021lectures}.

\begin{table}[tbp]
\centering
\caption{Comparison of the cited formulations.
\textbf{Advance obligation}: selection of an external delivery commitment
before uncertainty is resolved;
\textbf{Agent response}: modeled reports, choices, or acceptance influence
subsequent decisions;
\textbf{Cross-visit state}: decisions affect agent or resource state carried
into later interactions;
\textbf{Joint coupling}: explicitly connects all three features.
\checkmark{} explicitly modeled, $\sim$ related or partial treatment,
$\times$ not explicitly modeled.
Entries describe the cited formulations rather than the full scope of
each research area.}
\label{tab:related-work}
\footnotesize
\setlength{\tabcolsep}{3.5pt}
\renewcommand{\arraystretch}{1.22}

\begin{tabularx}{\textwidth}{
    L{2.25cm}
    Y
    L{1.75cm}
    C{1.35cm}
    C{1.25cm}
    C{1.25cm}
    C{1.35cm}}
\toprule
\textbf{Method} &
\textbf{Role in the Problem} &
\textbf{Paradigm} &
\textbf{Advance obligation} &
\textbf{Agent response} &
\textbf{Cross-visit state} &
\textbf{Joint coupling} \\
\midrule

\multicolumn{7}{l}{
\textit{A. Procurement and dynamic incentives}} \\

Supply-contract auctions~\cite{chen2007supply} &
Jointly determine procurement quantity and payments under private supplier costs &
Procurement &
$\times$ & \checkmark & $\times$ & $\times$ \\

Online procurement~\cite{badanidiyuru2012learning,singer2013pricing} &
Procures services from arriving agents through prices or bids under budget or task targets &
Online mechanism &
$\times$ & \checkmark & $\times$ & $\times$ \\

Dynamic mechanism design~\cite{pavan2014dynamic,cavallo2009persistent} &
Coordinates repeated participation with evolving private information and past allocations &
Dynamic mechanism &
$\times$ & \checkmark & \checkmark & $\times$ \\

Limited commitment~\cite{doval2022limited} &
Studies sequential mechanism choice with persistent private information
and limits on future commitment &
Dynamic mechanism &
$\times$ & \checkmark & $\sim$ & $\times$ \\

Ridesharing opportunity costs~\cite{ma2022spatio} &
Accounts for how current assignments affect drivers' future earning opportunities &
Pricing + dispatch &
$\times$ & \checkmark & \checkmark & $\times$ \\

\midrule
\multicolumn{7}{l}{
\textit{B. Advance obligations and subsequent delivery}} \\

Two-stage DR~\cite{satchidanandan2022twostage} &
Links day-ahead planning to real-time demand response using reported
distributions and realized conditions &
DR mechanism &
$\sim$ & \checkmark & $\times$ & $\times$ \\

Contract V2G~\cite{rahman2023v2g} &
Combines day-ahead bidding with paid discharge contracts and uncertain acceptance &
Contract + scheduling &
\checkmark & \checkmark & $\times$ & $\times$ \\

\midrule
\multicolumn{7}{l}{
\textit{C. EV charging and negotiated flexibility}} \\

Charging mechanisms~\cite{bitar2012deadline,gerding2011online,bae2021inducing} &
Coordinate charging capacity with driver deadlines, valuations, or service choices &
Charging mechanism &
$\times$ & \checkmark & $\times$ & $\times$ \\

Charging negotiation~\cite{sen2026consent} &
Prices charge and departure flexibility using forecast operational savings &
Negotiation + MPC &
$\times$ & \checkmark & $\times$ & $\times$ \\

Persistent charging~\cite{sen2026pv2b} &
Carries EV energy and charging consequences across recurring visits &
Persistent control &
$\times$ & $\times$ & \checkmark & $\times$ \\

\midrule
\multicolumn{7}{l}{
\textit{D. Coupled decisions across timescales}} \\

\textbf{PACT (ours)} &
\textbf{Selects advance commitments by anticipating negotiated flexibility,
charging, and energy carried across visits} &
\textbf{Sequential planning} &
\checkmark & \checkmark & \checkmark & \checkmark \\

\bottomrule
\end{tabularx}
\end{table}

\section{Sequential Model and Formulation Details}\label{app:formulation}

This appendix supplies the decision-process construction and comparison
definitions for Section~\ref{sec:formulation}.

\subsection{Information State and Dynamic Program}\label{app:formulation-state}

Decisions occur at commitment deadlines, arrivals, and charging steps.
The epoch index distinguishes decision phases that occur at the same clock time. Sampling those
inputs does not make later arrival energy exogenous: it is propagated through
\eqref{eq:external}. Observing an EV again reveals its current energy, not its
unobserved realized future depletion.

For the next epoch $t'$, the semi-Markov Bellman recursion is
\begin{equation}\label{eq:bellman}
V_t(x)=\min_a\E_\Psi[c(x,a)+V_{t'}(x')\mid x,a],
\end{equation}
over admissible actions, with $V=0$ after the final cycle step. At a negotiation
epoch, the transition includes the driver's private choice. The immediate
net cost is
\begin{equation}\label{eq:immcost}
c(x,a)=
\begin{cases}
c_t^{\mathrm{ch}} & \text{at charging step }t,\\
-\zeta^l_{k,v} & \text{at an accepted offer $\theta^l_{v,k}$ for session }(v,k),\\
0 & \text{at a rejected offer},\\
-\Cinc(q) & \text{at a commitment }q.
\end{cases}
\end{equation}
Set $\sigma_t=0$ outside DR windows. The charging-step cost is
\begin{equation}\label{eq:chcost}
\begin{split}
c_t^{\mathrm{ch}}={}&\Phi_t^e +\KFSL\sigma_t\Delta t +\KSOC\sum_{\substack{(v,k)\in\mathcal A:\\\tdep(v,k)=t}}o_k^v\\
&+\mathbf{1}_{\{t\in\Tpeak\}}\KDC(P_t-\pmaxpast)_+.
\end{split}
\end{equation}
The running peak is initialized to zero and updated after each peak-period
step. Its increments telescope to $\Phi^d$; shortfalls are assessed at departure,
wear when discharge occurs, and user costs once per accepted agreement.
Summing \eqref{eq:immcost} over the cycle therefore gives $\Jnet$.
From a random initial state $x_0$, \eqref{eq:pseq} equals $J^\star=\E V_0(x_0)$.

At the notification epoch on day $d-\tau$,
\begin{equation}\label{eq:commitdp}
V_{d-\tau}(x)=\min_{q\in\Q_d}
\{-\Cinc(q)+V^+_{d-\tau}(x;q)\}.
\end{equation}
The known capacity payment is separated from the uncertain continuation.
Each event's commitment is selected at its own deadline using the information
then available. The continuation includes future capacity revenues as well as
user costs and operating costs.

\subsection{\texorpdfstring{\Porc}{Oracle}: Perfect-Information Benchmark}
\label{sec:porc}

Given the realization $\psi\sim\Psi$ of the full cycle and every driver's true
requirement, the oracle imposes those requirements directly and solves offline
\begin{equation}\label{eq:porc}
\min_{\{r_t^v\},\{q_d\}}\quad
\Jnet(\psi).
\end{equation}
The deterministic program respects charger assignments and rate limits,
battery dynamics, no export, inter-session transitions, and penalized service
shortfalls from Section~\ref{sec:spec}--\ref{sec:costs}. It needs no menu.
This is an operating-cost benchmark with perfect future information; its
objective excludes user cost and differs from negotiating policies'
net site cost.

\section{Solution Approaches Extended}

\subsection{Charging Control Policy \texorpdfstring{\pich}{}}

The charging policy accounts for future visits by propagating each EV's energy through the inter-visit transition in Eq.~\eqref{eq:external}. Energy retained at departure therefore affects the energy available when the EV returns, after off-site use. Within $H_{\mathrm{ch}}$, MC-MPC evaluates how these transitions affect subsequent charging needs and DR delivery. Beyond this horizon, energy and the running monthly peak remain in the system state, but their subsequent costs are not explicitly evaluated through a learned terminal value function. The horizon comparisons in Table~\ref{tab:full} assess the effect of extending this lookahead.

After optimization, the fill heuristic uses available power headroom below $\pmaxpast$ to increase charging, subject to charger and battery limits. For bidirectional EVs, this refinement can raise energy above the agreed requirement $\Eneg(v,k)$, providing additional energy for later discharge or subsequent visits. For unidirectional EVs, charging remains limited to the agreed requirement. Additional energy above the agreement is free to the user and unannounced, and does not change exogenous off-site use under Assumption~\ref{ass:ext}.

During DR events, the controller can discharge available energy to reduce grid draw and penalties for exceeding the committed FSL, $P_d^{\mathrm{DR}}=P^{\mathrm{hist}}-q_d$. It balances this benefit against charging costs and departure requirements, so FSL compliance is not guaranteed. When no DR event lies within the planning horizon, the DR penalty term is inactive and charging is guided by energy and demand costs together with the remaining wear and service terms. This connects the policy to persistent V2B charging without DR commitments~\cite{sen2026pv2b}.

\begin{algorithm}[ht]
\caption{Real-Time Charging Policy \pich}
\label{alg:MP-MPC}
\KwIn{Initial state $x_0$; scenario count $|\mathcal F|$;
billing steps $\mathcal T$; horizon $H_{\mathrm{ch}}$;
initial monthly peak $\pmaxpast$}
\KwOut{Applied charging rates
$\{\tilde r_t^v\}_{t\in\mathcal T,\,v\in\mathcal V_t}$}

\For{$t \in \mathcal T$}{
    Update $x_t$ with observed EV energies, building load,
    arrivals, departures, and charger assignments\;
    Read outstanding commitments and accepted agreements
    from $x_t$\;

    \If{$\mathcal V_t \neq \varnothing$}{
        \For{$j = 1$ \KwTo $|\mathcal F|$}{
            Draw future inputs
            $\psi^{(j)} \sim \hat\Psi(\cdot \mid x_t)$
            over horizon $H_{\mathrm{ch}}$\;
            Use original requests for future arrivals
            whose agreements are not yet known\;
            Link recurring visits through
            Eq.~\eqref{eq:external}\;
        }

        Solve Eq.~\eqref{eq:saa} using the charging-step
        cost in Eq.~\eqref{eq:chcost}, outstanding DR
        commitments, and accepted departure requirements\;
        Extract the current rates
        $\mathbf r_t=(r_t^v)_{v\in\mathcal V_t}$,
        common to all scenarios\;

        Compute grid draw $P_t$ under $\mathbf r_t$
        using Eq.~\eqref{eq:power}\;
        Set $h_t \leftarrow \max\{0,\pmaxpast-P_t\}$\;
        Distribute $h_t$ equally among eligible EVs,
        subject to charger and battery limits, to obtain
        $\tilde{\mathbf r}_t$\;
        Limit unidirectional EVs to $\Eneg(v,k)$ and
        bidirectional EVs to $\Emax(v)$\;

        Apply $\tilde{\mathbf r}_t$ and update EV energies
        using Eq.~\eqref{eq:socdyn}\;
    }

    Compute realized grid draw $P_t$ using
    Eq.~\eqref{eq:power} and the applied rates\;
    \If{$t \in \mathcal T^{\mathrm{peak}}$}{
        $\pmaxpast \leftarrow \max\{\pmaxpast,P_t\}$\;
    }
    Retain updated EV energies and $\pmaxpast$
    for subsequent decisions\;
}
\end{algorithm}

\subsection{Coupling and Complexity}\label{sec:approach-coupling}
The policies coordinate through two within-day and two across-day quantities. Within a day, the commitment $q_d$ and the agreed requirements $\Eneg(v,k)$ enter \pich as constraints, and \pich's realized capability sets the flexibility that \pineg can offer and price. The coupling is two-way and is a dependency, not a temporal order, because arrival and charging epochs interleave through the day. Across days, only the stored energy of each returning EV, through \eqref{eq:external}, and the running peak $\pmaxpast$ enter later decisions. No buffer, banking price or event dual passes between policies.

The dominant cost is the charging solve: one optimization per control step per sampled scenario. The commitment policy \piDR adds $N$ charging simulations per candidate commitment, amortized over the operating day, and \pineg adds one pricing solve per arrival. All scenario solves within a step are independent and parallelizable.

\subsection{Advance DR Commitment}\label{app:commit}

At DR notification $\tau$, for event on day $d$, the DR commitment policy \piDR chooses the promised reduction $q_d\in\Q_d\subseteq[0,\Phist]$ and fixes the FSL at $\PDR=\Phist-q_d$. The finite candidate set $\Q_d$ includes a default commitment $q_0$. We learn how a DR commitment decision changes the net site cost $\Jnet$ under fixed policies $\pi' = (\pineg, \pich)$ for negotiation and charging, while the users' choices, including rejection, in turn, change the cost of meeting the commitment. With fixed $\pi'$, the negotiation offers and charging actions can still change to meet the changed commitment.

We fit a supervised regression model to simulated net-cost differences between candidate commitments. We select its regularization strength and commitment-selection threshold by the costs of the commitments chosen on held-out episodes. The regression coefficients are fitted by squared-error minimization.

Training episodes provide generated building loads, EV visits, and off-site consumption, as described in Section~\ref{sec:setup}. For each episode $i$, we first simulate all events using the default commitments $q_0$ and record the total net site cost $J^{\pi'}_{i,0}$. We then repeat the episode with only event $d$'s commitment changed to a candidate $q$, obtaining $J^{\pi'}_{i,d}(q)$. The episode inputs and random-seed settings remain unchanged between these runs. The simulator enforces physical limits and carries vehicle energy between visits.

The training cost is the difference in total episode cost:
\begin{equation}\label{eq:dfllabel}
y_{i,d}(q)=J^{\pi'}_{i,d}(q)-J^{\pi'}_{i,0}.
\end{equation}
Negative costs indicate savings relative to the default. These costs include changes in DR revenue, user payments to the site, and subsequent charging as vehicle energy carries between visits. Each regression sample corresponds to one episode, one event, and one candidate commitment. Its features are constructed at the event's notification state in the default run.

At notification, we construct a feature vector $\phi_d(x)$ from summaries of the observed state $x$, announced event information, and sampled futures $\mathcal{F}$. The state summaries include historical daily peaks, the day's arrival count, the number of connected EVs, their remaining charging requirements, and the recorded billing peak. The event information is as described in Section~\ref{sec:spec}, and the penalty-to-incentive ratio. Sampled futures provide event-window building-load statistics and estimates of EV availability, charging requirements, and surplus energy. True future loads, visits, and driver choices are unavailable to the predictor.

We also compute two preliminary FSL estimates. The first, $\hat q_1$, solves Eq.~\eqref{eq:saa} with sampled EV requirements fixed and no negotiation. The second, $\hat q_2$, uses sampled building load alone. For $\Phist>0$, we include $\hat q_1/\Phist$ and $\hat q_2/\Phist$ in the feature vector. These estimates summarize recommendations from the two simpler optimization problems.

We retain raw features from $\phi_d(x)$ whose values differ across the training examples, such as the number of connected EVs or forecast building load, standardize them, and record them in $z_d(x)$. The model input is $\phi_d(x)=[1,z_d(x)^\top]^\top$, including a bias term. For each candidate reduction $q$, the model predicts
\begin{equation}\label{eq:dflmodel}
\hat y(q,x)=\sum_{k=1}^{3}\delta^k w_k^\top\phi_d(x), \qquad \delta=\frac{q_0-q}{\Phist},
\end{equation}
for $\Phist>0$.
The model is cubic in the commitment change, with coefficients $w_k^\top\phi_d(x)$ that depend on the observed state and sampled futures. At the default $q=q_0$, $\delta=0$, so $\hat y(q_0,x)=0$.

Let $\mathcal S$ index the regression samples from all training episodes, with sample $s$ containing features $\phi_s$, normalized commitment change $\delta_s$, and simulated cost difference $y_s$. We fit $w_1,w_2,w_3$ by ridge regression:
\begin{equation}\label{eq:dflfit}
\min_{w_1,w_2,w_3}
\sum_{s\in\mathcal S}
\left(y_s-\sum_{k=1}^{3}\delta_s^k w_k^\top\phi_s\right)^2
+\lambda\sum_{k=1}^{3}\|w_k\|_2^2.
\end{equation}
The first term measures squared prediction error. The second penalizes large coefficients, where
$\|w_k\|_2^2=\sum_j w_{k,j}^2$ and $\lambda\geq0$ controls the penalty strength.

The operator selects the reduction with the lowest predicted cost difference if the savings exceeds $\epsilon\geq0$. Otherwise, it retains $q_0$:
\begin{equation}\label{eq:dflrule_app}
q_d=
\begin{cases}
\arg\min_{q\in\Q_d}\hat y(q,x)
& \text{if }\min_{q\in\Q_d}\hat y(q,x)<-\epsilon,\\
q_0 & \text{otherwise.}
\end{cases}
\end{equation}
For $\Phist=0$, we set $q_d=0$.

We select $\lambda$ and $\epsilon$ by leave-one-episode-out validation. For each candidate pair, we repeatedly fit the regression without one episode's labels, apply Eq.~\eqref{eq:dflrule} to its events, and sum the cost differences of the selected commitments. We choose the pair with the lowest average episode score, refit the regression on all training labels, and retain its coefficients and feature transformation for deployment. Thus, model selection minimizes held-out commitment costs, while coefficient fitting minimizes prediction error. The threshold $\epsilon$ is an empirically selected margin for switching from $q_0$, not a calibrated uncertainty bound.

The labels depend on the episode generator, driver-choice model, and downstream policies used during training. Each label changes only one commitment while retaining defaults at the other events, so validation does not jointly evaluate changes at several events. We therefore evaluate the fitted policy over complete episodes to capture interactions between its successive commitments. Algorithm~\ref{alg:commit-training} describes offline training, and Algorithm~\ref{alg:commit-inference} applies the fitted model at each notification. Once selected, $q_d$ fixes the event's FSL; subsequent negotiation and charging respond to this threshold without revising it.

\begin{algorithm}[t]
\caption{Offline training of the DR commitment model}
\label{alg:commit-training}
\DontPrintSemicolon
\KwIn{Training episodes, forecast scenarios $\mathcal{F}$,
DR commtiment set $\mathcal{Q}_d$, pre-computed $q_0$, and fixed
policies $\pi'=(\pineg,\pich)$}
\KwOut{Weights $w_1,w_2,w_3$, threshold $\epsilon$,
and retained feature indices}

$\mathcal S\gets\varnothing$\;
\ForEach{training episode $i$}{
    Compute $\hat q_1$ via Eq.~\eqref{eq:saa} with fixed EV requirements and no negotiation\;
    Compute $\hat q_2$ via Eq.~\eqref{eq:saa} with only sampled building load\;
    Include $\hat q_1/\Phist$ and $\hat q_2/\Phist$
    in the raw features\;    $J^{\pi'}_{i,0} \gets $ cost at default $q_0$\;
    \ForEach{event $d$ with $\Phist>0$}{
        Construct raw features at $x_{i,d}$ from observations,
        event information, sampled futures, and
        $\hat q_1/\Phist,\hat q_2/\Phist$\;
        \ForEach{evaluated candidate $q\in\Q_d$}{
            Repeat episode $i$, changing only event $d$'s
            commitment to $q$; obtain $J^{\pi'}_{i,d}(q)$\;
            Compute $\delta=(q_0-q)/\Phist$\;
            Add the raw features, $\delta$, and cost
            $J^{\pi'}_{i,d}(q)-J^{\pi'}_{i,0}$
            to $\mathcal S$, retaining the episode identity\;
        }
    }
}
Retain varying features (like connected EVs $\mathcal{V}_t$) and compute their training
means, and standardize\;
Select $\lambda$ and $\epsilon$ by holding out one episode at a time, and scoring the commitments selected by Eq.~\eqref{eq:dflrule} using the held-out episode's simulated cost-difference labels\;
Refit $w_1,w_2,w_3$ on all training labels using
Eq.~\eqref{eq:dflfit} with the selected $\lambda$\;
\end{algorithm}

\begin{algorithm}[t]
\caption{Online inference for advance DR commitment}
\label{alg:commit-inference}
\DontPrintSemicolon
\KwIn{Notification state $x$, announced event $d$,
forecast scenarios $\mathcal{F}$, DR commitment set $\Q_d$,
default $q_{0,d}$, trained weights, threshold $\epsilon$,
and retained feature indices}
\KwOut{Promised reduction $q_d$ and committed FSL $\PDR$}

\eIf{$\Phist=0$}{
    $q_d\gets0$\;
}{
    Extract state and DR-event features from $x$ and event $d$\;
    Compute building-load and EV-session statistics over $\TDR$ from forecast scenarios $\mathcal F$\;
    Compute $\hat q_1$ via Eq.~\eqref{eq:saa} with fixed EV requirements and no negotiation\;
    Compute $\hat q_2$ via Eq.~\eqref{eq:saa} with only sampled building load\;
    Include $\hat q_1/\Phist$ and $\hat q_2/\Phist$
    in the raw features\;
    Select and standardize features using the retained
    training indices to form $\phi_d(x)$\;
    \ForEach{$q\in\Q_d$}{
        Compute $\delta=(q_{0,d}-q)/\Phist$\;
        Evaluate $\hat y(q,x)$ using Eq.~\eqref{eq:dflmodel},
        holding $\phi_d(x)$ fixed\;
    }
    Select $q_d$ using Eq.~\eqref{eq:dflrule}\;
}
Fix $\PDR\gets\Phist-q_d$ for event $d$\;
\end{algorithm}
\section{Experiments: More details}\label{sec:gen_models}

\begin{figure}[htbp]
\centering
\begin{tikzpicture}
\begin{axis}[
    width=0.62\textwidth,
    height=0.4\textwidth,
    xlabel={Hour of Day (24-hour format)},
    ylabel={Number of Vehicles},
    xtick={0,3,6,9,12,15,18,21},
    ymajorgrids=true,
    grid style=dashed,
    tick label style={font=\footnotesize},
    label style={font=\footnotesize},
    title style={font=\bfseries\large},
    legend style={at={(1.03,1)}, anchor=north west, legend columns=1},
    legend cell align={left},
    enlargelimits=0.05,
]

\addplot[
    color=blue,
    mark=*,
    mark size=2.5pt,
    line width=0.8pt,
] coordinates {
    (0,0)    (1,70)   (2,0)    (3,1)    (4,4)    (5,25)
    (6,286)  (7,3421) (8,8976) (9,11099)(10,9651)(11,7127)
    (12,4376)(13,2443)(14,1336)(15,628) (16,359) (17,150)
    (18,84)  (19,51)  (20,32)  (21,6)   (22,1)   (23,0)
};
\addlegendentry{Arrivals}

\addplot[
    color=red,
    mark=triangle*,
    mark size=3pt,
    line width=0.8pt,
] coordinates {
    (0,0)     (1,69)   (2,0)    (3,0)    (4,1)    (5,1)
    (6,1)     (7,10)   (8,160)  (9,836)  (10,2173)(11,3931)
    (12,5755) (13,6929)(14,7240)(15,6725)(16,5815)(17,4450)
    (18,2910) (19,1755)(20,882) (21,373) (22,87)  (23,23)
};
\addlegendentry{Departures}

\end{axis}
\end{tikzpicture}
\caption{Hourly distribution of car arrivals and departures over all samples.}

\label{fig:car_arrival_departure}

\end{figure}
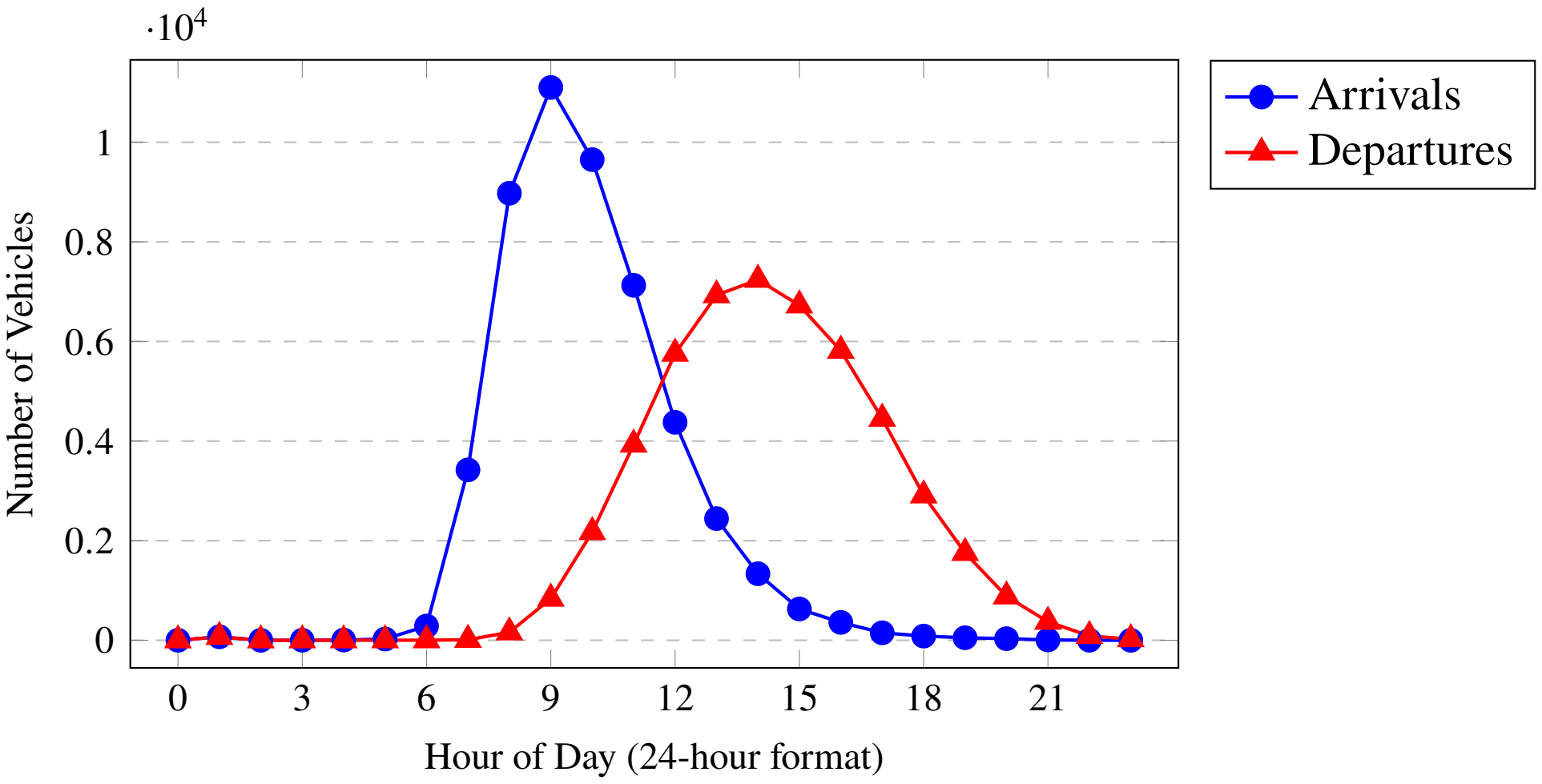

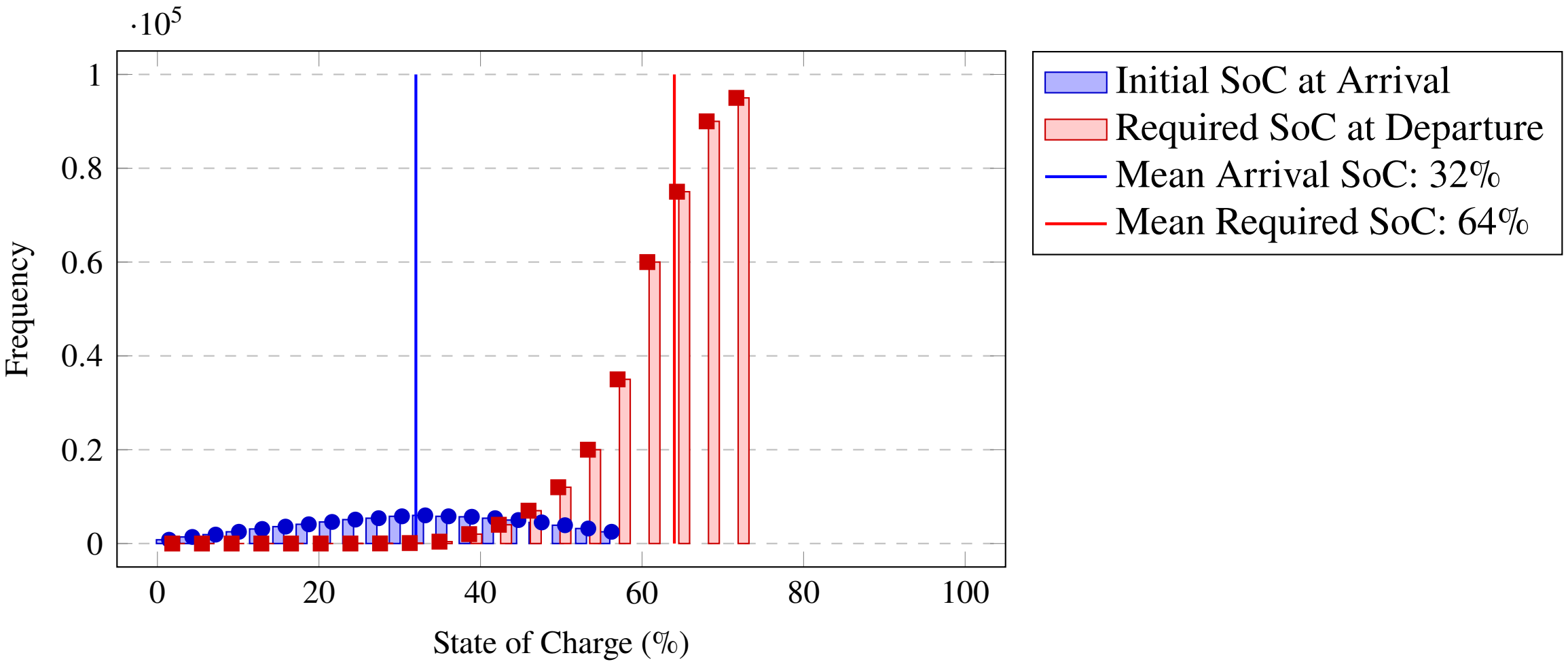
\begin{figure}[htbp]
\centering
\begin{tikzpicture}
\begin{axis}[
    width=0.62\textwidth,
    height=0.4\textwidth,
    xlabel={State of Charge (\%)},
    ylabel={Frequency},
    ymajorgrids=true,
    grid style=dashed,
    legend style={
        at={(1.03,1)}, anchor=north west,
        legend columns=1
    },
    legend cell align={left},
    tick label style={font=\footnotesize},
    label style={font=\footnotesize},
    enlargelimits=0.05,
    ymin=0,
    xmin=0,
    xmax=100,
]

\addplot+[
    ybar,
    bar width=3pt,
    bar shift=-2pt,
    fill=blue!30,
    draw=blue!80!black,
    area legend,
    x filter/.code={
        \pgfmathparse{\pgfmathresult*(32/(4455750/80300))}
    },
] coordinates {
    (2.5,800)   (7.5,1400)  (12.5,1900)
    (17.5,2500) (22.5,3100) (27.5,3600)
    (32.5,4100) (37.5,4600) (42.5,5100)
    (47.5,5400) (52.5,5800) (57.5,6000)
    (62.5,5800) (67.5,5700) (72.5,5400)
    (77.5,5000) (82.5,4500) (87.5,3900)
    (92.5,3200) (97.5,2500)
};
\addlegendentry{Initial SoC at Arrival}

\addplot+[
    ybar,
    bar width=3pt,
    bar shift=2pt,
    fill=red!20,
    draw=red!80!black,
    area legend,
    x filter/.code={
        \pgfmathparse{\pgfmathresult*(64/(34869162.5/400525))}
    },
] coordinates {
    (2.5,0)     (7.5,0)     (12.5,0)
    (17.5,0)    (22.5,0)    (27.5,0)
    (32.5,5)    (37.5,20)   (42.5,100)
    (47.5,400)  (52.5,2000) (57.5,4000)
    (62.5,7000) (67.5,12000)(72.5,20000)
    (77.5,35000)(82.5,60000)(87.5,75000)
    (92.5,90000)(97.5,95000)
};
\addlegendentry{Required SoC at Departure}

\addplot[blue, thick]
    coordinates {(32,0) (32,100000)};
\addlegendentry{Mean Arrival SoC: 32\%}

\addplot[red, thick]
    coordinates {(64,0) (64,100000)};
\addlegendentry{Mean Required SoC: 64\%}

\end{axis}
\end{tikzpicture}
\caption{Distributions of initial arrival SoC and
required departure SoC, rescaled to means of
32\% and 64\%, respectively.}
\label{fig:soc}
\end{figure}

\subsection{Forecast Generation. }\label{subsec:forecast_gen}
For each control step, the MC-MPC framework requires forecasts of building load and EV behavior (arrivals, departures, SoC requirements).
Building load forecasts are generated using standard autoregressive models fitted to the past month of building-meter data; electricity prices follow pre-published power utility rates and are assumed to be known a day ahead.

\paragraph{EV Behavior Forecast.} Figure~\ref{fig:car_arrival_departure} shows the ground-truth profiles of electric vehicle (EV) arrivals and departures, and Figure~\ref{fig:soc} depicts the distributions of State of Charge (SoC) at arrival and at departure. EV behavior is represented with generative probabilistic models learned from twenty-two months of real-world telemetry data.
Specifically, arrivals per 15-minute bin are forecast with a zero-inflated negative binomial (ZINB) model using features such as date, day of week, hour, and cyclical time-of-day encodings (sine and cosine of hour).
Arrival SoC is captured through a beta regression with day-of-week and cyclical time inputs.
Departure SoC is estimated with a second beta regression that conditions on arrival SoC in addition to day-of-week and time features.
Dwell times are sampled from a Weibull survival model whose hazard depends on day of week and arrival time.
In discussions with the building operator, we verified that EV arrival and departure times are driven only by user schedules rather than by building load or previous charging outcomes, so we presample arrivals, initial SoC, and parking durations. With this decoupling, charging actions do not influence future availability, allowing the controller to focus solely on achieving SoC objectives at minimum cost.

\paragraph{Model diagnostics.}
Table~\ref{tab:gen_metrics} lists concise goodness‑of‑fit statistics for each generative component that feeds the Monte‑Carlo SMPC.

\begin{table}[htbp]
\centering
\caption{Diagnostic metrics for generative EV behavior models}
\label{tab:gen_metrics}
\setlength\extrarowheight{2pt}
\small
\begin{tabular}{lccc}
\toprule
\textbf{Model} & \textbf{LL} & \textbf{AIC} & \textbf{Note} \\
\midrule
Arrival count (ZINB)    & $-2526$ & $5057$  & Pseudo-$R^2 = 0.34$ \\
Arrival SoC (Beta)      & $+128$  & $-241$  & Matches histogram well \\
Departure SoC (Beta)    & $+909$  & $-1801$ & Cond. on arrival improves fit \\
Stay duration (Weibull) & $-104$ & $-201$ & C-index $= 0.71$ \\
\bottomrule
\end{tabular}
\end{table}

\begin{itemize}
\item \textbf{Arrival counts.} The zero‑inflated negative‑binomial model explains roughly one‑third of the deviance (pseudo‑$R^{2}=0.34$), confirming that calendar and diurnal features capture meaningful variation in arrivals.
\item \textbf{Arrival \& departure SoC.} Both beta regressions achieve strongly negative AIC values, indicating parsimonious yet well‑fitting density estimates for battery state distributions.
\item \textbf{Stay duration.} The Weibull survival model attains an AIC near –200 and a concordance index around 0.71, reflecting useful predictive skill for dwell times.
\end{itemize}

These diagnostics support the credibility of the sampled future scenarios used by the MC-MPC controller.

\paragraph{Building Load Forecast.} Building demand can usually be predicted to within {$\approx$2–10\%} mean absolute percentage error (MAPE) over day‑ahead horizons\cite{cai2019day,yildiz2017review}.
We therefore create a “forecast’’ by adding zero‑mean Gaussian noise, tuned to that error band, to the realized load.
This keeps EV arrivals and departures as the dominant source of uncertainty and avoids entangling them with exogenous load‑forecast errors.
A fully coupled forecasting–control stack is left for future work.

\begin{figure}
    \centering
    \includegraphics[width=0.8\linewidth]{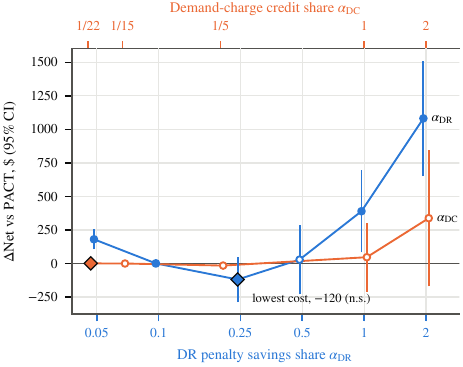}
    \caption{Sensitivity of PACT's net cost to the DR incentive share $\alpha_{\mathrm{DR}}$ and demand-charge share $\alpha_{\mathrm{DC}}$. Values show the change in net cost relative to the selected PACT configuration; error bars denote variability across runs.}
    \Description{Sensitivity of PACT's net cost to the DR incentive share $\alpha_{\mathrm{DR}}$ and demand-charge share $\alpha_{\mathrm{DC}}$. Values show the change in net cost relative to the selected PACT configuration; error bars denote variability across runs.}
    \label{fig:alpha_dc_dr}
\end{figure}
\begin{table}[tbp]
\centering
\caption{Robustness of PACT to charging requirements, user preferences, forecast shifts, and behavioral deviations. $\Delta$Net is relative to the PACT reference, except for requirement shifts, where it is relative to the paid, no-negotiation baseline.}
\label{tab:robust2}
\small
\setlength{\tabcolsep}{2.5pt}
\begin{tabular}{@{}lrrr@{}}
\toprule
Setting & $\Delta$Net (\%) $\downarrow$ & User \$/kWh $\downarrow$ & Rej.\,\% $\uparrow$ \\

\midrule
\multicolumn{4}{@{}l}{\textit{User preference shift}} \\
More flexible (both weights $\times0.75$)
    & $-2.1$ & 0.155 & 8.5 \\
Range-sensitive (SoC weight $\times1.5$)
    & $+0.2$ & 0.157 & 9.0 \\
Time-sensitive (departure weight $\times1.5$)
    & $+3.5$ & 0.161 & 9.7 \\
Less flexible (both weights $\times1.25$)
    & $+1.9$ & 0.159 & 9.4 \\

\midrule
\multicolumn{4}{@{}l}{\textit{Forecast and operating-distribution shift}} \\
Scenario futures from another month
    & $+29.5$ & 0.163 & 8.7 \\
Building-load forecast $+10\%$ bias
    & $+6.8$ & 0.155 & 8.8 \\
Building-load forecast $-10\%$ bias
    & $+12.3$ & 0.158 & 9.0 \\

\midrule
\multicolumn{4}{@{}l}{\textit{Users deviate from negotiated departure}} \\
10\% leave 1\,h early
    & $+1.7$ & 0.159 & 8.9 \\
25\% leave 1\,h early
    & $+3.9$ & 0.160 & 8.9 \\
10\% leave 1\,h late
    & $-0.2$ & 0.155 & 9.3 \\
25\% leave 1\,h late
    & $-0.03$ & 0.153 & 9.6 \\

\midrule
\multicolumn{4}{@{}l}{\textit{User choice model}} \\
Deterministic argmax
    & $-2.4$ & 0.145 & 2.5 \\

\midrule
\multicolumn{4}{@{}l}{\textit{Lower SoC requirements ($\times0.85$) (\textbf{$\Delta$ Net is vs. No negotiation}})} \\
No negotiation
    & Net: $5,573$ & 0.163 & --- \\
PACT
    & $-5.7$ & 0.097 & 41.6 \\
\midrule
\multicolumn{4}{@{}l}{\textit{Higher SoC requirements ($\times1.15$) (\textbf{$\Delta$ Net is vs. No negotiation}})} \\
No negotiation
    & Net: $5,812$ & 0.163 & --- \\
PACT
    & $-3.8$ & 0.164 & 6.7 \\

\bottomrule
\end{tabular}
\end{table}
\providecommand{\est}[1]{\textcolor{black}{#1}}
\begin{table}[tbp]
\centering
\caption{Scalability of PACT with 30 and 60 EVs, with similar bidirectional chargers ($\pm20$\,kW); $\Delta$Net is relative to the paid, no-negotiation baseline at the same fleet size. Times are 95th-percentile seconds per decision.}
\label{tab:scale}
\small
\setlength{\tabcolsep}{2.5pt}
\fitbox{%
\begin{tabular}{@{}lrrrrrr@{}}
\toprule
Setting & $\Delta$Net (\%) $\downarrow$ & User \$/kWh $\downarrow$ & Rej.\,\% $\uparrow$
    & \piDR (s) & \pineg (s) & \pich (s) \\

\midrule
\multicolumn{7}{@{}l}{\textit{15 EVs, 15 chargers (evaluated)}} \\
No negotiation
    & Net: $4,897$ & 0.172 & --- & 0.2 & --- & 10.8 \\
PACT
    & $-5.4$ & 0.148 & 8.6 & 0.2 & 39.6 & 1.7 \\

\midrule
\multicolumn{7}{@{}l}{\textit{30 EVs, 30 chargers ($2\times$)}} \\
No negotiation
    & \est{Net: $4,949$} & \est{0.172} & --- & \est{0.5} & --- & \est{24.8} \\
PACT
    & \est{$-5.9$} & \est{0.157} & \est{10.2} & \est{0.5} & \est{91.1} & \est{24.8} \\

\midrule
\multicolumn{7}{@{}l}{\textit{60 EVs, 60 chargers ($4\times$)}} \\
No negotiation
    & \est{Net: $5,528$} & \est{0.172} & --- & \est{0.8} & --- & \est{57.0} \\
PACT
    & \est{$-7.2$} & \est{0.164} & \est{13.9} & \est{0.8} & \est{209.1} & \est{57.0} \\

\bottomrule
\end{tabular}
}
\end{table}

\providecommand{\est}[1]{\textcolor{black}{#1}}
\begin{table}[tbp]
\centering
\caption{Comparison of policies for three coupled subproblems: persistent charging across EV visits, advance DR commitments, and user negotiation. Each group replaces one of PACT's policies, with reference and oracle cases shown separately. Net cost follows Eq.~\ref{eq:jnet}: Net = Bill $-$ DR rev. $+$ DR pen. $-$ User cost. Values with uncertainty are reported as mean $\pm$ standard deviation across scenarios. $\Delta$Net is the percentage change relative to PACT. Bill includes energy and demand charges before DR settlement; DR rev. is commitment revenue; DR pen. is the shortfall penalty; User cost is the net charging payment from users to the building (negative when the building pays users); \$/kWh is the user-paid price per kWh delivered; Rej.\,\% is the share of rejected offers; FSL\,\% is the fraction of $\Delta t$ intervals satisfying $P_t \leq \PDR$. Arrows indicate the preferred direction for each metric.}
\label{tab:full2}
\small
\setlength{\tabcolsep}{2pt}
\fitbox{%
\begin{tabular}{@{}rlrrrrrrrrr@{}}
\toprule
& & & &
\multicolumn{4}{c}{Components of Net Cost}
& \multicolumn{2}{c}{User Metrics} & \\
\cmidrule(lr){5-8}\cmidrule(lr){9-10}
\# & Policy
& \textbf{Net\,$\downarrow$}
& \textbf{$\Delta$Net \%\,$\downarrow$}
& Elec. Bill\,$\downarrow$
& DR rev.\,$\uparrow$
& DR pen.\,$\downarrow$
& User cost\,$\downarrow$
& \$/kWh\,$\downarrow$
& Rej.\,\%\,$\downarrow$
& FSL\,\%\,$\uparrow$ \\
\midrule

\multicolumn{11}{@{}l}{\textit{Reference: building only, no EVs or DR program}} \\
0 & Building only
& 9,146\,$\pm$\,504
& +97.4\%\,$\pm$\,10.4
& 9,146\,$\pm$\,504
& --
& --
& --
& --
& --
& -- \\
\midrule

1 & PACT, $\alpha_{\mathrm{DR}}=0.5$,
$\alpha_{\mathrm{DC}}=1/22$
& \textbf{4,633\,$\pm$\,597}
& --
& 10,553\,$\pm$\,622
& \textbf{5,739\,$\pm$\,439}
& 760\,$\pm$\,447
& 941\,$\pm$\,74
& 0.148
& 8.6\,$\pm$\,1.0
& 35.3\,$\pm$\,17.1 \\
\midrule

\midrule
\multicolumn{11}{@{}l}{\textit{Oracles}} \\

\rowcolor{gray!15}
19 & No menu, no rejection
& 4,051\,$\pm$\,499
& $-$12.6\%\,$\pm$\,6.6
& 10,380\,$\pm$\,609
& 5,244\,$\pm$\,336
& 3\,$\pm$\,6
& 1,088\,$\pm$\,77
& 0.173
& --
& 99.7\,$\pm$\,0.7 \\

\rowcolor{gray!15}
20 & Known user inconvenience, no rejection
& 3,895\,$\pm$\,474
& $-$15.9\%\,$\pm$\,6.5
& 10,392\,$\pm$\,614
& 5,420\,$\pm$\,330
& 3\,$\pm$\,8
& 1,080\,$\pm$\,77
& 0.172
& --
& 99.6\,$\pm$\,0.7 \\

\rowcolor{gray!15}
21 & Full flexibility, no rejection
& 2,956\,$\pm$\,473
& $-$36.2\%\,$\pm$\,10.5
& 9,910\,$\pm$\,538
& 6,042\,$\pm$\,462
& 0\,$\pm$\,0
& 912\,$\pm$\,75
& 0.149
& --
& 100.0\,$\pm$\,0.0 \\

\bottomrule
\end{tabular}%
}
\end{table}

\section{Results Extended}

\paragraph{Changing DR programs.}
Table~\ref{tab:dflregimes} in the main text shows that the learned commitment rule adapts to each program's incentive and penalty structure. Under R0, more conservative fixed commitments raise FSL from 26.9\% to 64.5\% and reduce penalties from \$695 to \$260, but also lower DR incentives from \$4,649 to \$3,915, increasing net cost. PACT instead favors lower FSL, preserving more DR revenue while accepting moderate penalties. Under R1, the balance shifts toward more conservative commitments because shortfalls are more costly, so the best policies operate at higher FSL. Under R2, penalties are negligible relative to incentives. PACT $\piDR$-specific achieves the lowest net cost at only 11.6\% FSL, earning \$1,172 while incurring just \$17 in penalties. Overall, the learned rule does not maximize FSL. PACT variants adapt commitment aggressiveness to program economics by balancing additional DR revenue against the marginal cost of penalties.

\paragraph{Robustness.}
Table~\ref{tab:robust2} provides the sensitivity results to changing user flexibility, building load uncertainty, users deviating from negotiated departures, using a $\argmax$ deterministic choice model, and changing the requested SoC uniformly across the users. We repeat the shift tests with MC-MPC commitments; PACT has lower net cost under every tested shift.

\paragraph{Scalability.} Table~\ref{tab:scale} estimates PACT's behavior when the site grows to 30 and 60 EVs, with a similar increase in bidirectional chargers. Decision time grows slightly faster than linearly with the fleet. At 60 EVs, a commitment, a negotiation, and a charging decision take at most 0.8\,s, 209\,s, and 57\,s at the 95th percentile, respectively. Net cost rises with the fleet because the same building must serve more charging energy under the same demand charge. PACT's advantage over the paid, no-negotiation baseline changes from 5.7\% to  7.2\%.  DR revenue is bounded by the building's baseline, whereas the credits PACT pays for concessions grow with the number of drivers. As more EVs compete for the same site capacity, the options PACT can offer become less favorable, so the estimated price paid by drivers rises from 0.148 to 0.164\,\$/kWh and rejection from 8.6\% to 13.9\%.

\paragraph{Hyperparameters.}
Fig.~\ref{fig:alpha_dc_dr} shows that PACT is relatively insensitive to moderate changes in either coefficient around the selected setting. For $\alpha_{\mathrm{DR}}$, net cost remains close to the PACT baseline over a broad range, but increases rapidly once the DR share becomes large ($\alpha_{\mathrm{DR}}\geq 1$). The demand-charge share is similarly stable from $1/22$ through $1/5$, while aggressive weighting at $\alpha_{\mathrm{DC}}=2$ substantially increases both cost and variability. Overall, the selected parameters lie in a broad stable region rather than relying on a narrowly tuned optimum.

\end{document}